\documentclass[sigconf,nonacm]{acmart}

\AtBeginDocument{%
  }

\usepackage{array}
\usepackage{booktabs}
\usepackage{float}
\usepackage{longtable}
\usepackage{colortbl}
\usepackage{ragged2e}

\begin{document}

\title[What Makes a Changing Robot Stay the Same?]{What Makes a Changing Robot Stay the Same? Identity Anchors in Modular Reconfiguration}

\author{Lingyun Chen}
\email{lch2@iu.edu}
\orcid{0009-0007-9191-0964}
\affiliation{
  \institution{Luddy School of Informatics, Computing, and Engineering, Indiana University Bloomington}
  \city{Bloomington}
  \state{IN}
  \country{USA}
}

\author{Qing Xiao}
\email{qingx@andrew.cmu.edu}
\affiliation{
  \institution{Human-Computer Interaction Institute, Carnegie Mellon University}
  \city{Pittsburgh}
  \state{PA}
  \country{USA}
}

\author{Zhennan Yi}
\email{yizh@iu.edu}
\affiliation{
  \institution{Luddy School of Informatics, Computing, and Engineering, Indiana University Bloomington}
  \city{Bloomington}
  \state{IN}
  \country{USA}
}

\author{Eli Blevis}
\email{eblevis@iu.edu}
\orcid{0000-0003-0195-2225}
\affiliation{
  \institution{Luddy School of Informatics, Computing, and Engineering, Indiana University Bloomington}
  \city{Bloomington}
  \state{IN}
  \country{USA}
}

\author{Selma Šabanović}
\email{selmas@iu.edu}
\orcid{0000-0002-2553-854X}
\affiliation{
  \institution{Luddy School of Informatics, Computing, and Engineering, Indiana University Bloomington}
  \city{Bloomington}
  \state{IN}
  \country{USA}
}

\renewcommand{\shortauthors}{Chen et al.}

\begin{abstract}
A modular robot may keep changing without being fully replaced. This flexibility raises a design question: what makes a changing robot remain the same robot? To explore this, we conducted hands-on co-design workshops using prototyping materials. Thirty-four participants designed and reconfigured robot concepts across study/work, chores, and social/leisure scenarios. We found the same parts could be reorganized into what participants considered different robots, while substantial bodily changes could remain within one robot’s continuity. Based on participant feedback, we identified three kinds of ``identity anchors'': bodily anchors in recognizable physical features, functional anchors in imagined purposes and characteristic ways of acting, and relational anchors in anticipated personality and shared history. Participants drew identity boundaries by prioritizing, combining, and navigating tensions among these anchors. We characterize how participants conceptualize identity continuity under modular reconfiguration, and propose design directions for identity-preserving modularity.
\end{abstract}

\begin{CCSXML}
<ccs2012>
   <concept>
       <concept_id>10003120.10003121.10011748</concept_id>
       <concept_desc>Human-centered computing~Empirical studies in HCI</concept_desc>
       <concept_significance>500</concept_significance>
   </concept>
   <concept>
       <concept_id>10010520.10010553.10010554</concept_id>
       <concept_desc>Computer systems organization~Robotics</concept_desc>
       <concept_significance>300</concept_significance>
   </concept>
</ccs2012>
\end{CCSXML}

\ccsdesc[500]{Human-centered computing~Empirical studies in HCI}
\ccsdesc[300]{Computer systems organization~Robotics}

\keywords{modular robots, robot identity, identity continuity, co-design, human-robot interaction}

\maketitle

\section{Introduction}\label{sec:intro}
Robots used in everyday life may need to do very different things \cite{vsabanovic2010robots, chen20253r, bartneck2024human, kaplan2005everyday}. A robot might help someone study or work \cite{ho2024s, yi2026rethinking}, take care of household chores \cite{yenamandra2023homerobot, levinson2026family, forlizzi2006service}, and support leisure or social activities \cite{shen2025artificial, jung2023enjoy}. These situations do not always call for the same body, tools, or capabilities \cite{tsai2018memory}. One way to cover diverse tasks is with several single-purpose robots \cite{moubarak2012modular, de2020robotic}. Another is with a single robot adapted as contexts change \cite{seo2019modular,dai2024research,rossini2026concert}. Neither is simply better: purpose-built forms can fit particular tasks more closely \cite{de2020robotic, kulz2024optimizing}, but relying on separate task-specific devices can lead to an accumulation of products that may become obsolete as their intended uses or users' needs change \cite{blevis2007sustainable, mankoff2007environmental}. An adaptable robot concentrates those uses into one platform and may potentially support a longer lifespan at some cost to fit \cite{hauser2020roombots, chen2026robots}.

Modularity is one way to build adaptability into a single robot \cite{ clune2013evolutionary, ethiraj2004modularity}. By allowing components to be added \cite{rossini2026concert, seo2019modular}, removed \cite{cordie2024enabling}, replaced, or rearranged, a modular robot can be reconfigured as tasks and needs change. Prior work has explored how modular robots can adapt to different tasks and environments \cite{yim2000polybot, sproewitz2009roombots, sprowitz2010roombots, moreno2017emerge}. More recent work has also considered how reconfiguration can respond to different users and changing needs over time \cite{chen2026robots}. These works show that modularity can support repair and longer-term use because a robot does not need to be replaced as a whole when one part no longer fits or stops working \cite{gabor2025hugo, cordie2024enabling}. But making a robot easier to change also raises a question about what needs to stay the same.

This question matters when a robot is used over time. People may become familiar with how a particular robot looks \cite{walters2008avoiding, leite2013social}, behaves \cite{gabor2025hugo, peck2022self}, and responds \cite{dai2024research}. The robot may learn their preferences and become part of everyday routines \cite{abendschein2022novelty}. Through repeated use, it can also build a history with the user \cite{blevis2007sustainable, jung2011deep}. These experiences can make a robot feel like a particular robot instead of an interchangeable product \cite{odom2009understanding, zhao2025robot}. If part of that robot is later replaced, people may care about more than whether its function has been restored. They may also care about whether the robot they knew is still there. What counts as the same robot therefore bears on whether a robot is kept and repaired or set aside and replaced. 

Prior human-robot interaction (HRI) research has shown that robot identity can be shaped by both embodiment and interaction \cite{jackson2021design, mollahosseini2018role, lee2006can}. Work on re-embodiment and multi-embodiment further shows that one identity does not always have to remain tied to one physical body \cite{luria2019re, lee2021robo, laity2025robot}. These studies, however, typically begin from an identity that is already defined and then examine what happens when it moves across bodies \cite{dai2024research}. A modular robot is a less clear case: it changes piece by piece, and its body, its tools, and the role it serves may each change at different moments \cite{seo2019modular}, so there may be no single point at which one robot is replaced by another \cite{cordie2024enabling, gabor2025hugo, bolotnikova2025optimized}. This makes the boundary itself the open question. As more of a robot can be replaced, rearranged, or transformed, at what point is it no longer the same robot?

We conducted materials-based co-design workshops with 34 participants, including 19 teenagers and 15 adults. Participants designed robots for three everyday scenarios: study/work, household chores, and social/leisure activities. They began with one configuration and could keep, remove, replace, rearrange, or add parts as they moved between scenarios. We did not require the three configurations to remain the same robot. This allowed participants to express preferences for either adapting one robot across contexts or designing separate robots for different tasks, without imposing a particular identity boundary. After the design activity, participants reflected on whether they saw their configurations as one robot or multiple robots, what made them feel the same or different, and what would happen if important parts later needed to be repaired or replaced. We ask:
\begin{itemize}
    \item \textbf{RQ1:} How do people reconfigure a modular robot across everyday scenarios, and how do they organize the resulting configurations as one or multiple robots?
    \item \textbf{RQ2:} What qualities and logics do people use to decide whether a reconfigured robot remains the same robot?
\end{itemize}

We found that participants drew different boundaries around what could still count as the same robot. Some kept one robot across all three scenarios, while others separated particular scenarios into different robots. More importantly, these boundaries did not follow the amount of physical material that stayed the same. Participants sometimes reused the same parts but described the result as a different robot. Others changed much of the body and still saw one continuing robot. What mattered was which qualities they treated as carrying the robot through those changes. We call these \textit{identity anchors}. For some, the anchor was a recognizable part of the body. For others, it was how the robot acted and what role it served, or the personality, memory, and history that could build through continued use.

This paper makes three contributions:
\begin{itemize}
    \item \textbf{Empirical evidence that robot identity does not follow physical continuity.} Across workshops with 34 participants, the same parts were reassembled into what participants considered a different robot, and a substantially changed body was treated as one continuing robot.
    \item \textbf{Three kinds of identity anchors: bodily, functional, and relational.} Participants located continuity in recognizable physical features, in how the robot acted, or in its anticipated personality and history. We show how participants prioritize, combine, and navigate tensions among these anchors when drawing identity boundaries.
    \item \textbf{Design implications for identity-preserving modularity.} We describe how modular systems might let users designate their anchors, protect those anchors across reconfiguration, and support more than one robot on the same modules.
\end{itemize}

\section{Related Work}

\subsection{Modular and Reconfigurable Robot Embodiment}
Robot embodiment has increasingly been treated as something that can be reconfigured rather than as a fixed physical form \cite{zhao2025modular, bolotnikova2025optimized, dewi2026craft}. Research on modular robots has explored systems built from interchangeable parts that can be rearranged for different tasks and environments \cite{seo2019modular, rossini2026concert}. Much of this work treats reconfiguration as a technical capability 
\cite{dokuyucu2023achievements}. For example, PolyBot demonstrated how modular units could reorganize into different configurations for locomotion across varying terrains \cite{yim2000polybot, yim2007modular}. Roombots extended modular reconfiguration into domestic environments by proposing robotic modules that could assemble into adaptive furniture \cite{sproewitz2009roombots, sprowitz2010roombots}, while EMeRGE provided an open modular platform for rapidly constructing and testing different robot morphologies \cite{moreno2017emerge}. These systems show that a robot's physical form does not need to remain fixed.

Human-computer interaction (HCI) and HRI have explored other forms of physically reconfigurable embodiment in which the robot's body changes during use \cite{ichihashi2024swarm, schadenberg2025goo, rasmussen2012shape, koike2024sprout}. \citet{schadenberg2025goo}'s Goo-y robot uses inflation and articulated movement to change its volume and form, becoming smaller to pass through narrow spaces or shifting posture to communicate movement and urgency. Ichihashi et al.'s Swarm Body takes a different approach: multiple small robots whose collective shape, density, and arrangement change dynamically, so that the body itself assembles and disassembles as interaction demands shift \cite{ichihashi2024swarm}. These examples show that reconfiguration can change not only what a robot can do but also how it moves and communicates \cite{ichihashi2024swarm, schadenberg2025goo, nakanishi2024dynamic}.

Recent research has begun to extend this technical understanding of reconfiguration toward questions of how adaptable robot forms might support changing human needs over time \cite{colle2025co, antony2026introducing, chen2026robots}. Chen et al., for example, used modular co-design to examine how people imagined a single robot changing from childhood through adulthood and older adulthood, showing how one robot could remain useful as its form and functions changed across life stages \cite{chen2026robots}. From a sustainability perspective, relying on multiple purpose-built robots may contribute to the accumulation and eventual disposal of products, reflecting a broader concern in sustainable interaction design \cite{blevis2007sustainable,odom2009understanding}. Related work has also framed modularity as a route to repair and longer product lifetimes, since a worn or outdated part can be replaced without discarding the whole robot \cite{gabor2025hugo, cordie2024enabling}.

These works show how robots can change their physical form and behaviors, and what those changes can support in terms of functions and uses of the robot \cite{qi2024fault}. They say less about when those changes still belong to the same robot. A modular robot may keep some parts while replacing others, and its body, capabilities, and role may change at different times \cite{zhao2025modular,bolotnikova2025optimized}. Existing work has largely examined how robots can reconfigure rather than how people decide whether a changed configuration is still the same robot \cite{vu2023modular,lu2025morphology}. Modular reconfiguration is therefore a problem of continuity as well as adaptability, which turns attention to how robot identity is constituted and maintained through physical change \cite{bransky2024mind, miranda2024robot}.

\subsection{Robot Identity and Continuity}
Prior HRI research has examined how robot identity is shaped by physical embodiment \cite{mollahosseini2018role, duffy2004robots}, including appearance and voice \cite{walters2008avoiding, abubshait2017you, mcginn2019can, van2025role}, and by behavior and interaction \cite{lee2006can, shaghaghi2026impact}. Related research has also explored robot social identity, examining how robots perform different identities and how these representations shape interactions with people \cite{miranda2024case, winkle2021flexibility, seaborn2022identified, miranda2026diverse}. Other work has examined questions of identity representation, equity, and ethical risks in robotics \cite{nam2026not, axelsson2025speculative, williams2023eye}.

Research on identity continuity raises a related but distinct question: whether a robot remains the same individual robot when its embodiment changes. \citet{jackson2021design}, for example, distinguish robot identity from both mind and body, arguing that these dimensions need not stand in a one-to-one relationship. A robot's perceived identity may therefore persist even when its embodiment changes \cite{koay2016prototyping, laity2025robot}, and the reverse can also occur: one physical body can be understood as hosting different identities \cite{moore2026meet}. Luria et al. studied re-embodiment, in which a social presence moves between bodies, and co-embodiment, in which several presences share one body, showing that an identity need not stay attached to a single physical body \cite{luria2019re}. More recently, Bransky et al.'s Identity Design Framework proposes twelve design principles at the individual, group, and societal levels, including recognisability, behavioural consistency, identity continuity, memory, and persistent goals at the individual level \cite{bransky2026designing}. These studies establish that robot identity can involve multiple qualities that are not necessarily tied to a single embodiment. 

Related product design research has examined how distinctive visual features and consistent design languages support recognition across products \cite{mccormack2004speaking, karjalainen2007looks, karjalainen2010designing}. Such visual consistency may make different products recognizably related, but does not necessarily mean they are perceived as the same individual artifact. Identity also takes on weight through repeated and long-term use \cite{matheus2025long, de2016long}. Over time, people become familiar with how a particular robot looks, behaves, and responds \cite{walters2008avoiding, leite2013social}, and the robot may learn their preferences and settle into everyday routines \cite{abendschein2022novelty}. Through this accumulated history a robot becomes a particular robot rather than an interchangeable product \cite{de2015sharing, odom2009understanding}, which makes repair and replacement more than a functional question: what users want preserved may be the characteristics that made the robot recognizable and familiar, not only its capabilities \cite{bransky2026designing, bransky2026identity}.

Modular robots complicate this picture in a specific way \cite{belke2023morphological, gerbl2024parts}. Work on re-embodiment and multi-embodiment typically defines the relationship between identity and body in advance: an agent is presented as moving from one body to another, or several bodies are presented as belonging to one agent \cite{luria2019re, reig2020not, bransky2024mind}. A modular robot instead changes piece by piece \cite{knospler2024tendrilbot,pagliocca2024modular,knospler2024reconfigurable}. Components are replaced, the overall form is reorganized, and capabilities or role may shift along the way, with no clear moment at which one robot becomes another \cite{gabor2025hugo}. While \citet{chen2026robots} considered identity continuity as part of adaptation across life stages, less is known about how people draw boundaries between one continuing robot and different robots across modular reconfiguration. We address this gap by examining how participants prioritize, combine, or navigate tensions among bodily, functional, and relational qualities when making these judgments.

\section{Method: Co-Designing Modular Robots through Scenario Reconfiguration}

To investigate how people reason about robot identity while adapting a modular robot to fit different everyday contexts, we conducted three in-person, materials-based co-design workshops, each lasting approximately 90 minutes. Participants created and reconfigured their own robot concepts, so that decisions about what should change and what should remain emerged through the design activity itself. Each participant built a robot for one everyday scenario and then considered how it might change across two more (\textit{study/work}, \textit{chores}, and \textit{social/leisure}), after which a semi-structured interview asked whether the resulting configurations were the same robot or different ones, and why.

\subsection{Participants}
We recruited 34 participants across three workshop sessions: 19 teenagers (P1-P19), aged 15 to 17 (M = 15.9, SD = 0.7), and 15 adults (P20-P34), aged 18 to 33 (M = 25.2, SD = 4.5). We intentionally included participants from these two life stages to bring different everyday experiences into the design activity. Our aim was not to conduct a developmental comparison between teenagers and adults or to estimate age effects. We considered participants' everyday experiences when interpreting the tasks, robot roles, and reconfiguration decisions they described.

The 19 teenagers participated in one workshop conducted as part of a university summer camp. Their everyday experiences included schoolwork, family life, leisure, and household tasks, which gave them familiar contexts for the three scenarios. The 15 adults participated across two workshop sessions and were recruited through university mailing lists, email invitations, and word of mouth. Adults brought experience with independent work, household responsibilities, and maintaining everyday technologies. These experiences provided a different context for thinking about changing, repairing, or replacing a robot.

All three workshop sessions followed the same study procedure and used the same scenario prompts and material-based design activities. The difference in group sizes reflected the recruitment settings and participant availability. Because all sessions followed the same procedure, we analyzed the full sample together without comparing teenagers and adults as separate groups. Participant demographics and prior robot experience are summarized in Table~\ref{tab:participant_demographics}.

\begin{table*}[ht]
\caption{Participant Demographics and Experience with Robots}
\centering
\small
\renewcommand{\arraystretch}{1.2}
\setlength{\tabcolsep}{4pt}
\begin{tabular}{
  >{\raggedright\arraybackslash}p{0.09\linewidth}  %
  >{\raggedright\arraybackslash}p{0.08\linewidth}  %
  >{\raggedright\arraybackslash}p{0.05\linewidth}  %
  >{\raggedright\arraybackslash}p{0.25\textwidth}  %
  >{\raggedleft\arraybackslash}p{0.24\textwidth}  %
}
\specialrule{0.12em}{0em}{0em}
\textbf{Participant} & \textbf{Gender} & \textbf{Age} & \textbf{Education} & \textbf{Robot Experience} \\
\specialrule{0.1em}{0em}{0em}

P1 & M & 15 & High school student & Limited experience \\
P2 & M & 17 & High school student & Limited experience \\
P3 & M & 15 & High school student & Limited experience \\
P4 & F & 16 & High school student & Limited experience \\
P5 & M & 17 & High school student & No prior experience \\
P6 & M & 17 & High school student & Have used in everyday life \\
P7 & F & 15 & High school student & No prior experience \\
P8 & F & 16 & High school student & Limited experience \\
P9 & M & 16 & High school student &  Limited experience \\
P10 & M & 17 & High school student & No prior experience \\
P11 & M & 15 & High school student & No prior experience \\
P12 & M & 15 & High school student & Limited experience\\
P13 & M & 16 & High school student & No prior experience \\
P14 & M & 16 & High school student & Limited experience \\
P15 & M & 16 & High school student & Limited experience \\
P16 & M & 15 & High school student & Limited experience \\
P17 & M & 16 & High school student & Limited experience \\
P18 & M & 16 & High school student & Limited experience \\
P19 & M & 16 & High school student & Limited experience  \\\specialrule{0.1em}{0em}{0em}
P20 & F & 19 & Undergraduate student & Limited experience \\
P21 & F & 28 & Ph.D. student & Have used in everyday life \\
P22 & F & 18 & High school graduate & Limited experience \\
P23 & F & 26 & Master's degree & No prior experience \\
P24 & F & 32 & Ph.D. student & Limited experience \\
P25 & M & 25 & Master's degree & Limited experience \\
P26 & F & 27 & Master's degree & Limited experience \\
P27 & F & 23 & Master's degree & Limited experience \\
P28 & M & 23 & Bachelor's degree & Have used in everyday life \\
P29 & F & 28 & Master's degree & Limited experience \\
P30 & F & 24 & Ph.D. student & Limited experience \\
P31 & F & 33 & Ph.D. student & Limited experience \\
P32 & F & 26 & Master's degree & No prior experience \\
P33 & F & 28 & Master's degree & Limited experience \\ 
P34 & F & 18 & Undergraduate student & No prior experience \\
\specialrule{0.12em}{0em}{0em}
\end{tabular}
\\
    \footnotesize
    \textit{Note.} P1--P19 participated in the teenager workshop conducted as part of a university summer camp. P20--P29 participated in the first adult workshop, and P30--P34 participated in the second adult workshop.
\label{tab:participant_demographics}
\end{table*}

\subsection{Ethics}

All study procedures were reviewed and approved by our university's Institutional Review Board (IRB). Adult participants reviewed and signed an informed consent form before participation. For the summer-camp workshop, parents or legal guardians provided written parental consent during camp check-in on the first day. Before the workshop began, we explained the study procedures, voluntary nature of participation, and participants' right to withdraw in age-appropriate language, and obtained assent from all teen participants. Participants were reminded that they could skip any question, take a break, or stop participating at any time without penalty. Participants were compensated at a rate of \$20 per hour for their time.

To protect participants' privacy, identifying information was removed from the research dataset. Audio recordings were transcribed and de-identified, and design artifacts and photographs of robot configurations were labeled using participant identifiers (P1-P34). Study data were stored securely and used only for research purposes. In reporting our findings, we use participant identifiers to maintain confidentiality.

\subsection{Material Prompt Kit}
\begin{figure}
    \centering
    \includegraphics[width=0.6\linewidth]{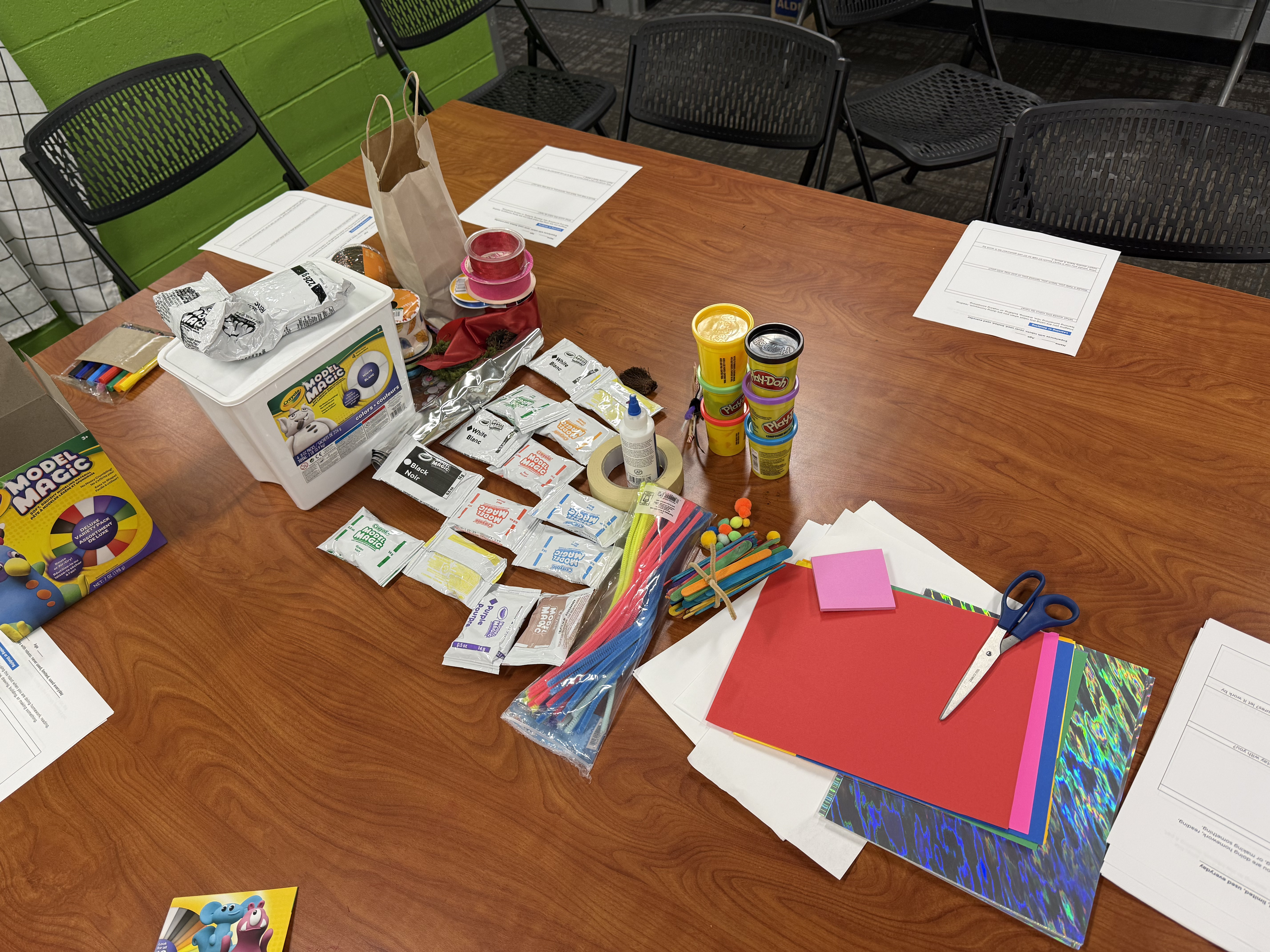}
    \caption{Materials provided during the modular robot co-design workshop, including modeling clay, craft sticks, pipe cleaners, pom-poms, paper, markers, tape, glue, and other craft supplies.}
    \Description{A workshop table arranged with a range of physical prototyping materials for the modular robot co-design activity. Participants could use modeling clay, Play-Doh, craft sticks, pipe cleaners, pom-poms, colored and reflective paper, markers, tape, glue, and other supplies to construct and reconfigure their robot designs.}
    \label{fig:materials}
\end{figure}

To support open-ended exploration of robot form, we used a material prompt kit consisting of materials with varied tactile and structural items. These included soft materials such as felt, fabric, cotton, yarn, and other textiles; lightweight rigid materials such as cardboard, wooden craft sticks, and plastic or acrylic pieces; flexible and deformable materials such as wire and mesh; and smaller decorative or functional elements such as stickers and googly eyes. We also provided connectors such as clips, ties, and adhesive so that parts could be added, removed, and rearranged (see \autoref{fig:materials}). 

These materials were selected as accessible prototyping resources that could be quickly shaped, combined, and reconfigured during the workshop. They were used to represent imagined robot bodies and components, not to reproduce the materials from which a future robot might actually be built. We did not provide a predefined body template or specify what should count as a part, module, or main body. The materials instead served as tangible resources for exploring how robot forms and components might connect and change.

\subsection{Study Design}
All three workshops followed the same procedure, with the same materials, instructions, and scenario prompts. At the beginning of each workshop, we introduced the concept of a modular robot as a robot whose parts could be kept, rearranged, removed, replaced, or added as its use changed. We showed examples of modular robots in humanoid, animal-like, furniture-like, and more abstract forms in order to emphasize that the robot did not need to resemble a conventional or existing robot. Participants were told that there was no correct robot form, that their designs did not need to resemble existing robots, and that the activity was not a test of craft or engineering ability. They first spent several minutes exploring the materials by touching, bending, connecting, and rearranging them. 

\subsubsection{Scenario-Based Hands-on Design}

Participants then completed three rounds of hands-on design, each lasting approximately 8-10 minutes (24-30 minutes in total). The activity was organized around three everyday scenarios:

\begin{itemize}
    \item \textbf{Study/Work}: studying, creative work, reading, or working;
    \item \textbf{Chores}: everyday household chores or practical tasks; and
    \item \textbf{Social/Leisure}: relaxation, entertainment, play, or social activities.
\end{itemize}

For each scenario, participants were asked to imagine the robot being used in that context, to adapt it to fit, and to consider what it would do, how it would look, and how they would interact with it. They then used the provided materials to construct a robot representing their ideas. Participants chose the order in which they completed all three scenarios. We recorded the scenario order for each participant but did not constrain or counterbalance it. Where separate configurations are shown in our figures, the scenario labels follow participants' design sequence from left to right. Combined scenario labels indicate configurations shared across multiple scenarios, rather than the order within that group. After completing one scenario, participants moved to another and considered how their design could support the new activities. They could retain their existing configuration, modify it by adding or removing parts, or construct a different robot.

We did not specify which parts had to remain across scenarios or define any part as the robot's core. Participants decided for themselves what should stay the same and what could change as the robot moved between scenarios. Although the activity initially encouraged participants to consider reconfiguring one robot, they were free to design separate robots for different scenarios, because they might prefer specialized robots for different tasks instead of adapting one robot to serve every context. Requiring all configurations to remain the same robot would have constrained these preferences and limited our ability to examine how participants drew boundaries between one continuing robot and different robots.%

After each scenario, participants documented the current configuration on a short worksheet. They described what the robot did, its main components, and how they imagined interacting with it. They then notified a researcher so that the configuration could be photographed before it was changed for the next round.

\subsubsection{Reflection and Interview}

After completing the scenario-based design activity, participants took part in a semi-structured interview lasting approximately 15-25 minutes. We grounded the interview in the robots they had just made. We first asked participants to walk us through their designs across the three scenarios, explaining what they had retained, added, removed, replaced, or transformed across configurations.

We then asked whether the configurations felt like the same robot or different robots, and why. We asked which part or quality felt most important to preserve and whether changing it would make the robot feel like a different robot. We also asked participants to consider a robot that kept the same body but lost its memories and personality. Finally, we asked about repair, replacement, and anticipated attachment, including whether participants would want to preserve the robot's identity over time.

We introduced these explicit identity questions only after participants had completed their designs. During the design rounds, participants were free to decide how much of their previous configuration to retain without being asked to preserve a particular identity. The interview therefore elicited their explanations of these design decisions after the configurations had been completed.

\subsection{Data Collection and Analysis}

Workshops and interviews were audio-recorded and transcribed using automated transcription, followed by manual checking against the recordings. Our dataset consisted of transcripts, completed worksheets, photographs of each configuration, and researcher notes. For each participant, we examined the worksheets alongside the corresponding photographs to identify which components were retained, added, removed, or replaced across scenarios, and how these changes related to the intended functions and interactions described in the worksheets. We then compared these observations with participants' interview accounts to interpret their reconfiguration decisions and identity judgments.

We adopted an interpretive qualitative approach \cite{adams2008qualititative,boehner2007hci} and conducted primarily inductive thematic analysis \cite{clarke2014thematic,braun2006using}. The first author conducted the primary coding and developed codes and candidate themes through repeated analysis of participants' accounts and design artifacts \cite{morriss2024themes}. The research team discussed and refined these codes and themes. We reconstructed each participant's design trajectory and classified the resulting configurations as one or multiple robots based on participants' own identity judgments rather than component retention or visual similarity.

We then compared these trajectories across participants. For those who designed across all three scenarios, we identified four reconfiguration strategies: one persistent robot across all three scenarios, one robot with changing body parts, one robot for two scenarios and another for the third, and three separate robots. P31$_{\text{33/F}}$, who wanted a robot only for chores, was retained as a distinct case. We next coded participants' explanations of identity continuity and difference. We coded bodily anchors when participants identified recognizable physical features as important to continuity; functional anchors when continuity depended on the robot's intended purpose or characteristic ways of acting; and relational anchors when participants associated continuity with personality, memory, familiarity, or anticipated relationships. Codes could overlap when participants explicitly linked multiple qualities to identity continuity, but not simply because a component served several roles. For relational anchors, we distinguished qualities introduced by participants themselves, such as personality (e.g., P26$_{\text{27/F}}$) and personal history (e.g., P31$_{\text{33/F}}$), from accounts elicited through specific interview prompts, such as anticipated attachment in response to questions about repair (e.g., P6$_{\text{17/M}}$). Contrasting cases in which physical persistence and perceived identity diverged informed Section~\ref{sec:mismatch} and the bodily, functional, and relational identity anchors in Section~\ref{sec:anchors}.

To examine task similarity, we compared participants' intended activities and required capabilities across scenarios with their reconfiguration choices and identity judgments. We also compared participants' recorded scenario sequences, including starting scenarios and subsequent transitions, across reconfiguration strategies and identity judgments. When participants considered multiple scenarios together (Table~\ref{tab:anchor-distribution}, Panel A), we treated them as a combined design stage instead of assigning an order within that group. Because participants designed and evaluated their own robot concepts without interacting with functioning robots, we interpreted their identity judgments as accounts of how they conceptualized continuity during design. We considered participants' life stages and workshop contexts when interpreting their design choices, but did not systematically compare identity judgments between age groups.

\section{Findings}

Among our participants, modular reconfiguration did not produce a single understanding of what it meant to adapt ``one robot.'' We report three findings: how participants organized configurations as one or multiple robots (Section~\ref{sec:4.1strategies}), how perceived identity diverged from material continuity (Section~\ref{sec:mismatch}), and finally the identity anchors participants used to judge whether a robot remained the same (Section~\ref{sec:anchors}).

\begin{figure*}[t]
    \centering
    \includegraphics[width=1\linewidth]{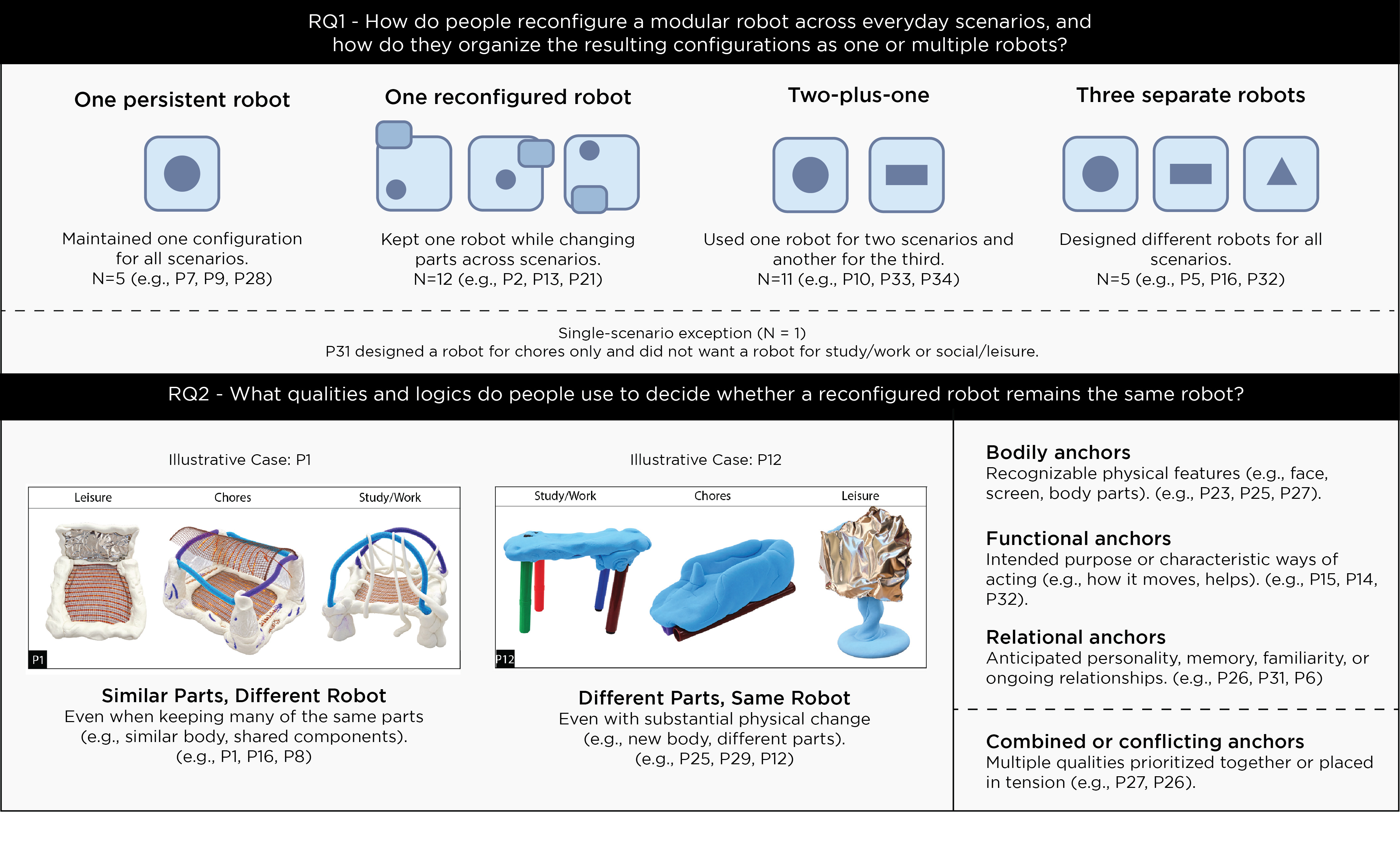}
    \caption{Overview of findings addressing RQ1 and RQ2, showing reconfiguration strategies across 34 participants, the divergence between physical and identity continuity, and how participants prioritize, combine, and navigate tensions among bodily, functional, and relational identity anchors.}
    \Description{The figure is divided into two sections. The upper section illustrates four reconfiguration strategies: one persistent robot (n = 5), one reconfigured robot (n = 12), two-plus-one (n = 11), and three separate robots (n = 5). One additional participant (P31) designed a robot for chores only. The lower section presents physical prototypes from P1 and P12, contrasting how similar parts can constitute different robots and how substantially different configurations can represent the same robot. On the right, three identity anchors (bodily, functional, and relational) are described, highlighting how participants assigned different importance to these qualities, combined them, or navigated tensions between them.}
    \label{fig:overview}
\end{figure*}

\subsection{Reconfiguration Revealed Different Boundaries of ``One Robot''}\label{sec:4.1strategies}
Participants designed for three scenarios (study/work, chores, and social/leisure) and could keep, change, or replace the robot between them. They organized the three scenarios in four ways: one persistent robot across all three (N=5), one robot whose body parts changed across all three (N=12), one robot for two scenarios and a separate robot for the third (N=11), and three separate robots (N=5). One participant, P31$_{\text{33/F}}$, designed a robot for chores only and did not want one for the other two scenarios. These patterns show how participants drew different identity boundaries across tasks, sometimes preserving one robot despite substantial changes and sometimes distinguishing robots that shared components.

\subsubsection{One Persistent Robot Across All Three Scenarios}

\begin{figure}[t]
    \centering
    \includegraphics[width=1\linewidth]{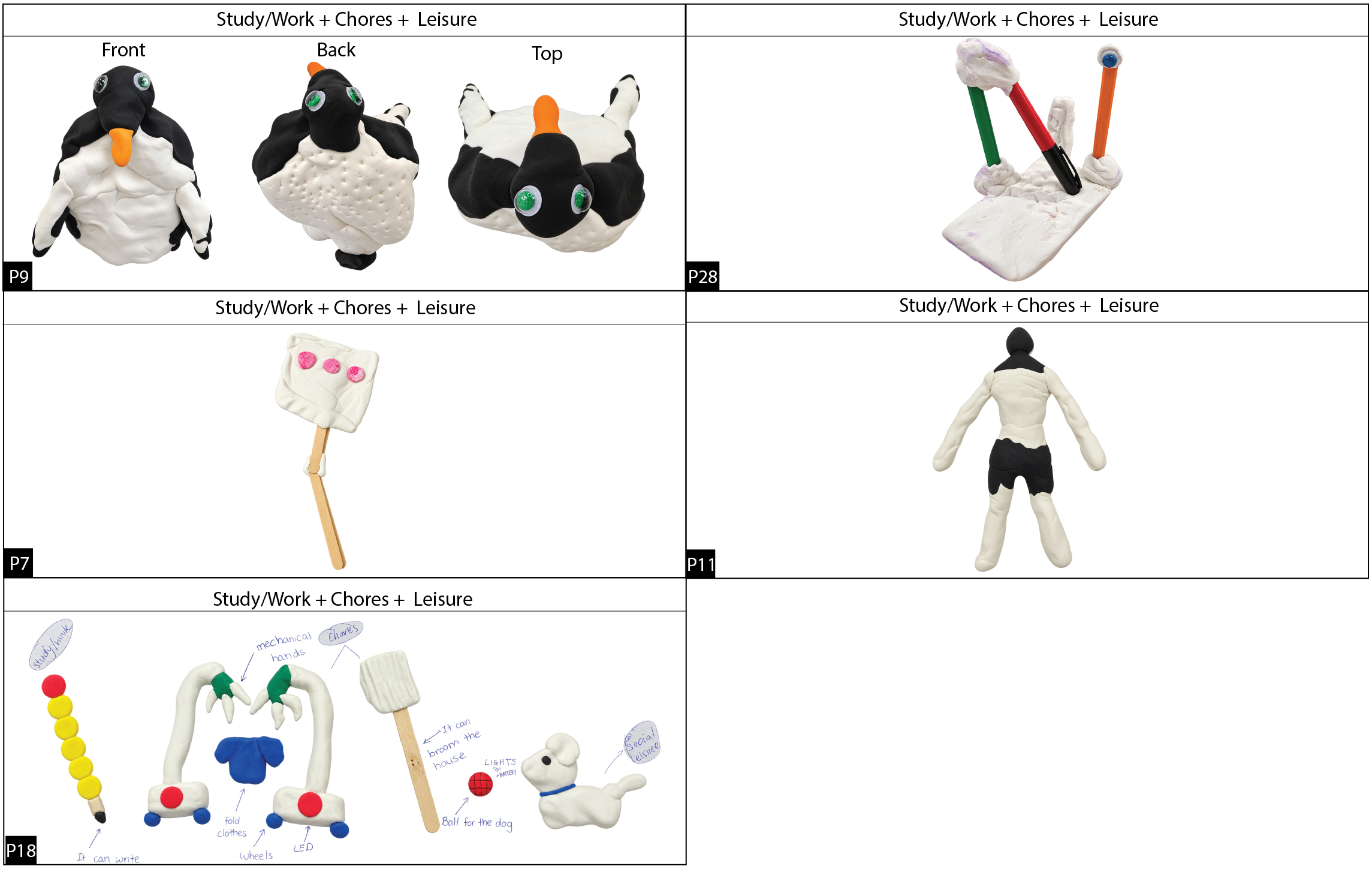}
    \caption{Examples of participants who used one largely persistent embodiment across study/work, chores, and social/leisure. P9, P28, P7, P11, and P18 relied mainly on multifunctional components, modes, or small additions rather than rebuilding the robot for each context.}
    \Description{Examples of participants who used one largely persistent embodiment across study/work, chores, and social/leisure. P9 created a penguin-shaped robot shown from multiple views; P28 created a compact white base with upright components; P7 created a small screen-like form on a stand; P11 created a humanoid figure; and P18 combined several mechanical and tool-like components. Each design was intended to support all three scenarios with limited physical reconfiguration.}
    \label{fig:F_4.1.1}
\end{figure}

Some participants (N=5) imagined a single robot whose existing embodiment could support all three scenarios (see \autoref{fig:F_4.1.1}). For them, adaptation did not require repeatedly rebuilding or reconfiguring the robot. The same body could take on different functions through different modes or by using its existing capabilities in different ways. Keeping one configuration was also seen as simpler than creating specialized forms for each scenario. Across these designs, adaptation came less from visibly replacing body parts and more from the versatility built into the robot from the outset.

P9$_{\text{16/M}}$ designed a penguin-shaped robot that combined several functions. The front acted as a phone stand, while the back contained a speaker system. The tail provided controls for navigating music, and the movable arms allowed the penguin to dance in the social/leisure scenario. These features were not exchanged when the context changed. Instead, different parts became active in different modes. He explained that it was \textit{``kind of easier to have everything in one,''} describing his design as a \textit{``universal robot''} with \textit{``different modes.''} 

P28$_{\text{23/M}}$ similarly kept a small notebook-like body across scenarios, with most changes happening through software. He saw little need to redesign its form because most changes involved digital features. Even after adding capabilities, he described it as \textit{``still the same one,''} since it \textit{ ``still does the same thing''.}

Other participants followed a similar logic. P7$_{\text{15/F}}$ built a compact, screen-centered robot across scenarios, using different controls to answer study questions, operate household appliances, and play entertainment content. It could also fold into a lamp when not in use. P11$_{\text{15/M}}$ imagined a humanoid, general-purpose assistant with arms, voice interaction, and app control. P18$_{\text{16/M}}$ described his design as a \textit{``very versatile robot''}. Its existing components supported writing, household chores, and play without requiring substantial changes to its overall form.

For these participants, one robot could serve different contexts without substantial changes to its body. Its existing capabilities supported multiple roles across scenarios.

\subsubsection{One Robot with Changing Body Parts Across All Three Scenarios}
For some participants (N=12), using one robot across contexts did not require keeping its body visually stable. They treated reconfiguration itself as the way one robot could move between roles. Across their designs, the extent of change varied considerably. Some attached or removed task-specific tools while leaving a recognizable body intact. Others exchanged larger components or reconstructed much of the embodiment. All considered their changing configurations to represent one robot.

\paragraph{\textit{\textbf{Adding or removing tools.}}}

\begin{figure}[t]
    \centering
    \includegraphics[width=1\linewidth]{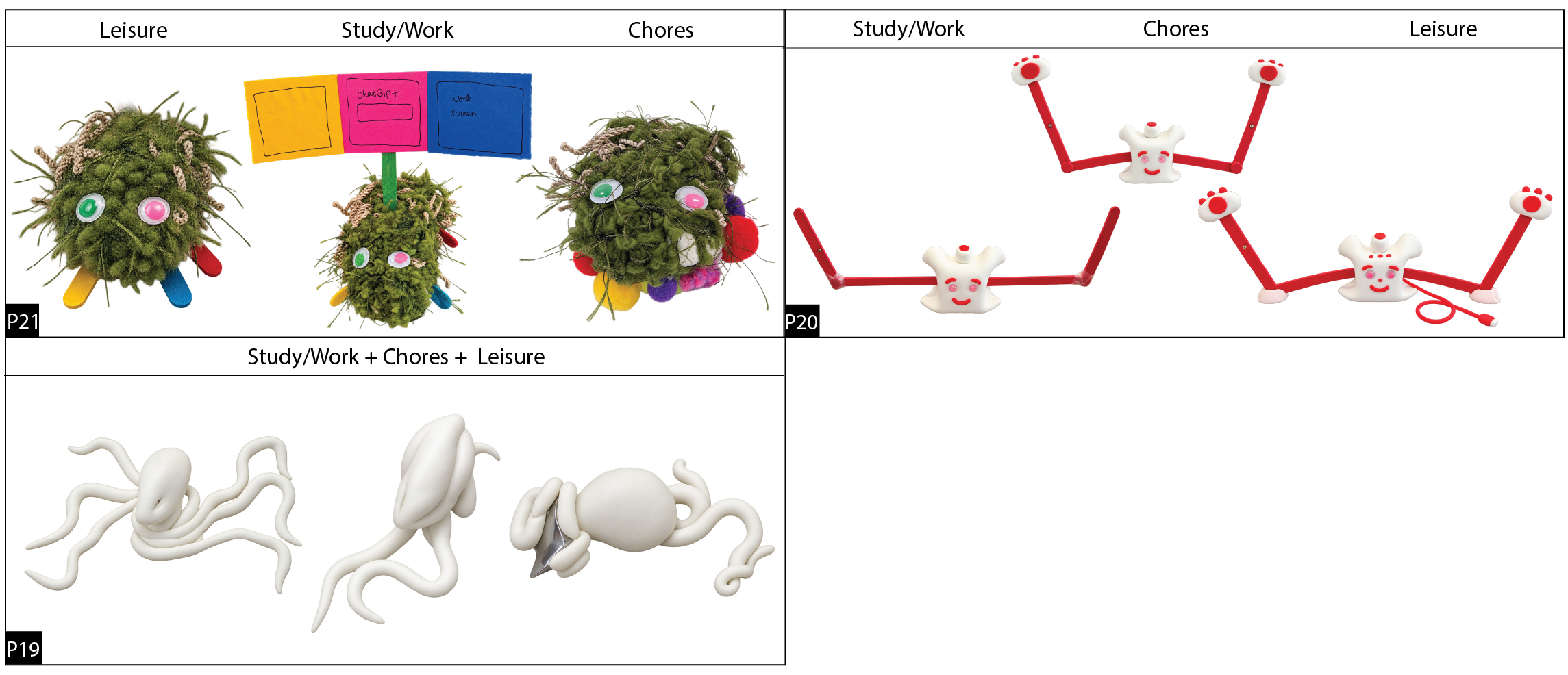}
    \caption{Examples of tool-level reconfiguration within one continuing robot. P21, P20, and P19 added, removed, repositioned, or repurposed task-specific features while retaining a recognizable central body. For P21 and P20, configurations are shown in design order from left to right (P21: leisure $\rightarrow$ study/work $\rightarrow$ chores; P20: study/work $\rightarrow$ chores $\rightarrow$ leisure).}
    \Description{Examples of localized tool-level reconfiguration within one continuing robot. P21 retained a fluffy round companion body while changing screen and cleaning-related features; P20 retained a small central body while changing the positions and ends of long arms; and P19 retained an octopus-like body while repositioning its flexible appendages across scenarios.}
    \label{fig:F_4.1.2a}
\end{figure}

Several participants (N=6) adapted one robot across scenarios by attaching, removing, or repurposing task-specific tools while keeping a recognizable central body (see \autoref{fig:F_4.1.2a}). P21$_{\text{28/F}}$ began, for social/leisure, with a fluffy, animal-like companion designed to feel comfortable to live with every day. She carried this body into the work scenario because she associated soft objects with support and comfort while working: \textit{``I have a lot of stuffed animals on my desk,''} and she wanted \textit{``that kind of mental support for my everyday work and feel pleasant during my work.''} For work, she added a screen but kept the companion form around it. For chores, she modified the textured features on its underside so it could mop. 

P20$_{\text{19/F}}$ offered a more task-oriented version of the same logic. She exchanged task-specific attachments for music practice, dishwashing, and leisure, imagining components that could be easily detached, reattached, and replaced. Similarly, P19$_{\text{16/M}}$ built adaptability into a soft, octopus-like body. Its malleable arms could be used or repositioned across tasks, while its surface could potentially function as a changeable display. He explained that an octopus could \textit{``look like anything for its different jobs,''} allowing its existing parts to be repurposed. 

Participants changed the robot’s capabilities by exchanging tools and accessories, while a stable body helped preserve continuity across contexts.

\paragraph{\textit{\textbf{Swapping body components.}}}

\begin{figure}
    \centering
    \includegraphics[width=1\linewidth]{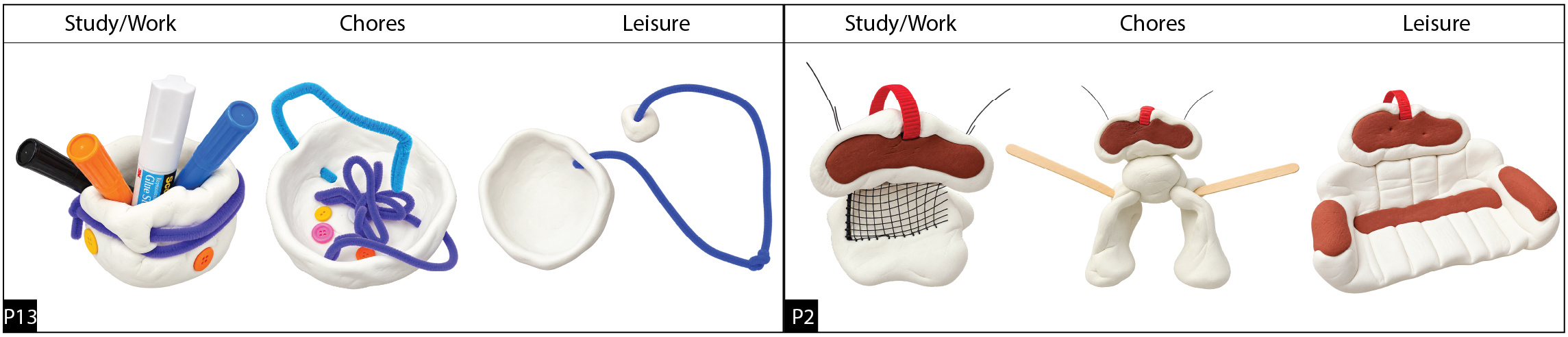}
    \caption{Examples of body-level reconfiguration within one continuing robot. P13 and P2 changed major components, mobility, and overall form across scenarios while still treating the configurations as the same robot. For both participants, configurations are shown in design order: study/work $\rightarrow$ chores $\rightarrow$ leisure.}
    \Description{Examples of larger body-level reconfiguration within one continuing robot. P13 retained a container-like central structure while changing surrounding components across study/work, chores, and leisure. P2 changed a red-and-white robot from a compact study/work configuration to a mobile chores configuration and then to a substantially reorganized leisure configuration.}
    \label{fig:F_4.1.2b}
\end{figure}

Some participants (N=6) changed larger parts of the body rather than only attaching or removing tools (see \autoref{fig:F_4.1.2b}). These changes could reshape how the robot moved and what its body was built to do.

P13$_{\text{16/M}}$ built his three configurations around a container-like body while changing the parts around it. His study/work robot used wheels to move around and carry supplies. For chores, he removed the wheels and added a pipe. The robot then became a self-watering planter. For leisure, the body changed again into a food-preparation robot with a blender inside and arms for adding ingredients. He repeatedly rebuilt how the body moved and operated for each scenario.

P2$_{\text{17/M}}$ pushed this strategy further. He transformed a stationary study robot into a mobile chores robot with treads and arms. For leisure, he went further, \textit{``removing the entire body''} so that only its head remained as a projector. Despite this change in form, he still regarded it as the same robot. He pointed instead to what remained underneath the changing body: \textit{``same UI, same chip.''} 

For these participants, modularity changed more than the robot's tools. They could replace its mobility, reshape its body, or remove most of it while still treating these forms as configurations of one robot.

\subsubsection{One Robot for Two Scenarios, Another Robot for the Third}

\begin{figure}[t]
    \centering
    \includegraphics[width=1\linewidth]{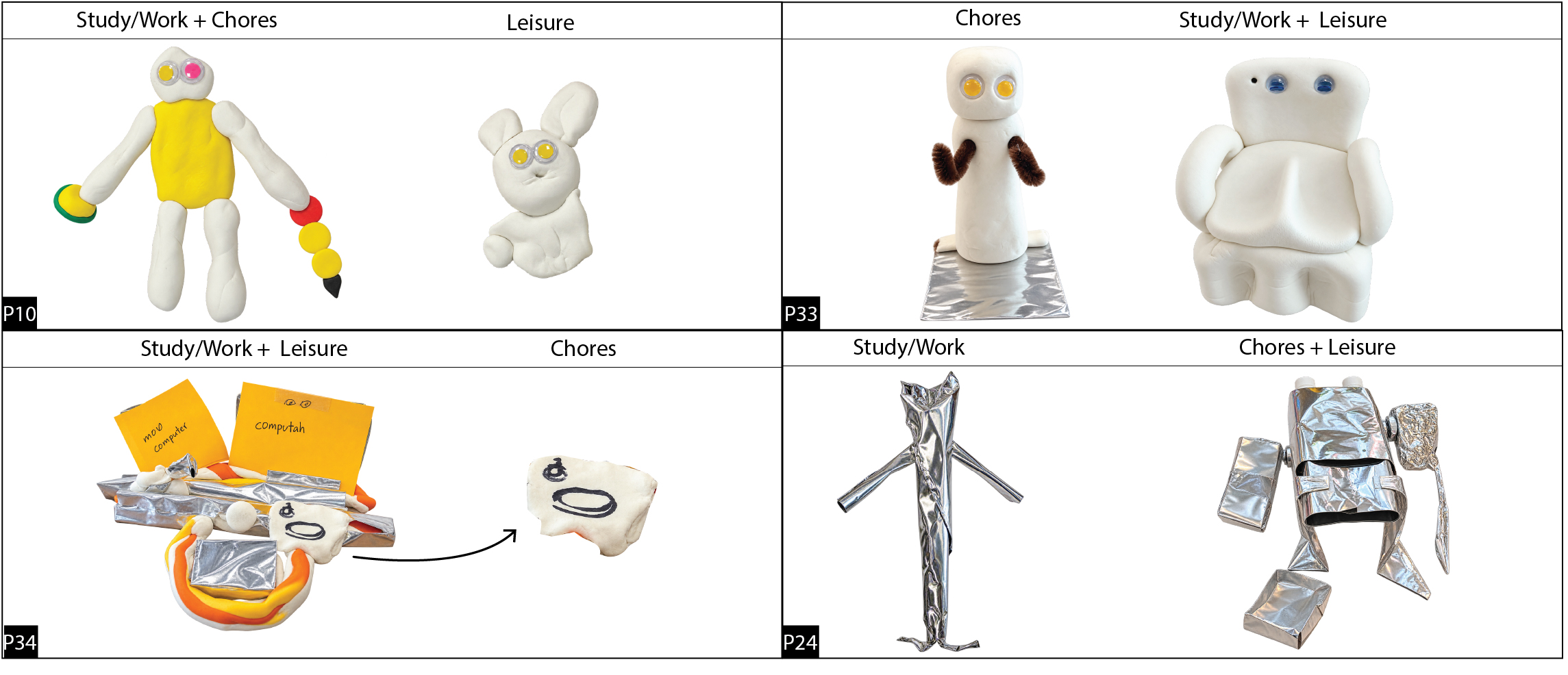}
    \caption{Examples of the two-plus-one pattern, in which one robot served two scenarios while a separate robot served the third. P10, P33, P34, and P24 illustrate different ways of grouping the three scenarios.}
    \Description{Examples of participants who used one robot for two scenarios and a separate robot for the third. P10 paired study/work and chores and created a separate bunny-like leisure robot; P33 separated chores from study/work and leisure; P34 also separated chores from study/work and leisure; and P24 separated study/work from a robot used for chores and leisure.}
    \label{fig:F_4.1.3}
\end{figure}

Eleven participants drew a boundary between two scenarios they felt could be served by one robot and a third that required another (see \autoref{fig:F_4.1.3}). They grouped scenarios when the robot could retain a compatible role, form, or way of being used, and separated the scenario that demanded a qualitatively different kind of support.

For some participants (N=6), leisure was the scenario that stood apart. P10$_{\text{17/M}}$ grouped study/work and chores around one task-oriented robot that could write for him and wash dishes, both helping when he was tired after school. For leisure, however, he created a bunny-shaped robot for dance battles. He called the bunny a separate robot, explaining that dancing was \textit{``completely different than studying or just doing chores.''} He wanted a different kind of experience from it: the first robot helped him get things done, while the bunny was something to have fun with. The boundary was not between individual tasks, but between practical assistance and a more entertainment-oriented role.

Some participants (N=4) instead separated chores from the other two. P33$_{\text{28/F}}$ used the same chair-like robot for both work and leisure and considered the two configurations to be the same robot. For work, it supported posture, monitored working time, and captured content; for leisure, it mainly changed its angle and material to provide massage, becoming softer and more comfortable. Chores like packing, however, required a separate robot with task-specific tools for weighing and packaging. She described this robot as specific to the packing task. For her, the boundary emerged between a robot that could remain part of everyday activities and one whose embodiment was built around a specialized physical task. P34$_{\text{18/F}}$ made a related distinction: study/work and leisure both required her to be present and interact with the robot, whereas the chores robot was \textit{``just like doing stuff you don't want to do.''} For these participants, chores often crossed the boundary because they imagined physical household work as requiring a different kind of embodiment and a different relationship to the user.

P24$_{\text{32/F}}$ drew the boundary in yet another way, pairing chores with social/leisure while separating study/work. This exception reinforces that no scenario inherently belonged to a particular robot.

These cases show that a robot's identity boundary did not simply follow the three scenario labels. Participants selectively grouped scenarios based on perceived task compatibility and whether the robot could maintain a coherent role or way of acting across them.

\subsubsection{Three Roles Warrant Three Different Robots}

\begin{figure}[t]
    \centering
    \includegraphics[width=1\linewidth]{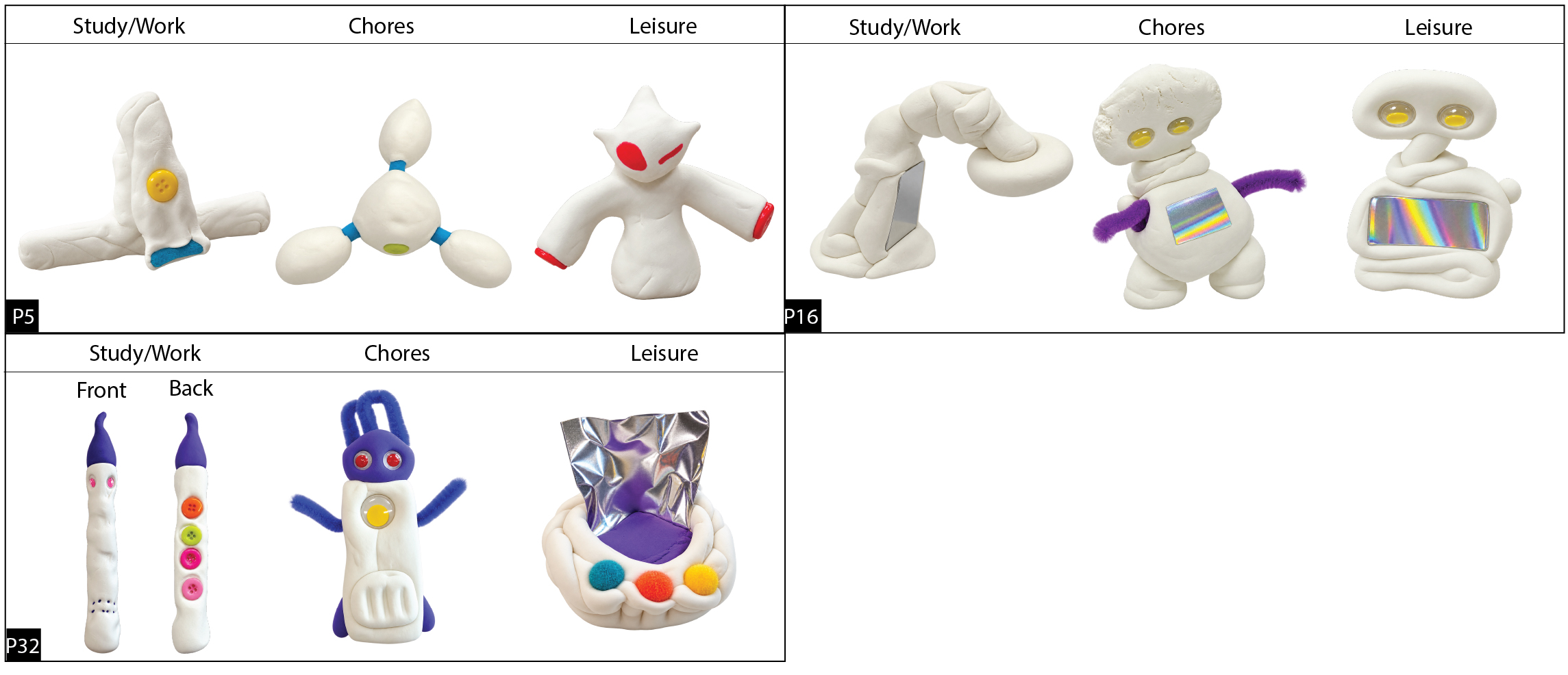}
    \caption{Examples of participants who treated study/work, chores, and social/leisure as three different robots. P5, P16, and P32 retained some visual or material continuity across configurations but described the resulting robots as distinct.}
    \Description{Examples of participants who treated study/work, chores, and social/leisure as three different robots. P5 created three task-specific forms; P16 reused some recognizable components across three different configurations; and P32 created three distinct robots while imagining that they could share underlying software or personality.}
    \label{fig:F_4.1.4}
\end{figure}

Some participants (N=5) treated the three scenarios as calling for three different robots (see \autoref{fig:F_4.1.4}). Instead of stretching one robot across contexts, they designed each robot around what it was specifically meant to do. Changing the scenario could change the organizing idea of the robot itself.

P5$_{\text{17/M}}$ explained that he deliberately tried to \textit{``make silhouettes specifically for the tasks they're going into, and what they'd need.''} For chores, he created a gecko-inspired robot whose large arms and tail allowed it to crawl across windows while carrying cleaning supplies. His study/work robot was a desk-mounted laser lamp that illuminated and tracked the area where someone was writing. Leisure became a \textit{``beat 'em up bot,''} a toy whose magnetic parts could pop off when children played against one another. For him, each task shaped the robot's body from the outset, instead of simply determining which tools should be added to a shared form.

Other participants still separated the three robots even when some elements carried across configurations. P16$_{\text{15/M}}$ retained the same head and screen across his designs. Similarly, P32$_{\text{26/F}}$ imagined three robots sharing the same personality and backend as a \textit{``multi-agent''} system. Both distinguished their robots based on their different functions despite these shared qualities.

These cases show that three robot identities did not require three unrelated bodies. Different tasks could motivate entirely different forms, but identity could also separate while substantial physical or even computational continuity remained. For these participants, a change in what the robot was for could outweigh what remained physically the same.

\subsubsection{Task Similarity and Scenario Order}

Across participants, each individual starting scenario appeared in more than one reconfiguration strategy, and participants who separated one scenario did so at different points in their design sequence. Across the four reconfiguration strategies, 13 participants began with study/work alone, four with chores alone, and five with leisure alone, while 11 initially considered multiple scenarios together. Participants who began with study/work alone adopted three different reconfiguration strategies: one reconfigured robot (N=7), two-plus-one (N=2), and three separate robots (N=4). P21$_{\text{28/F}}$ began with leisure and retained a companion-like body for study/work because both activities involved emotional comfort (Figure \ref{fig:F_4.1.2a}). P2$_{\text{17/M}}$ began with study/work and maintained one robot across substantially different tasks, locating continuity in its interface and chip (Figure \ref{fig:F_4.1.2b}). Despite following the same scenario order as P2$_{\text{17/M}}$, P16$_{\text{15/M}}$ considered his three configurations different robots because their functions changed, even though recognizable components remained. These cases suggest that participants could maintain identity continuity across different tasks and scenario sequences, while similar components and identical scenario sequences did not necessarily lead to the same identity judgments.

\subsection{Same Parts $\neq$ Same Robot; Different Parts $\neq$ Different Robot}\label{sec:mismatch}

Material persistence and perceived identity diverged in both directions. Physical continuity refers to retaining components; visual consistency to shared recognizable features or design language; and identity continuity to participants' judgments that configurations represent the same individual robot. The following cases show that neither physical continuity nor visual consistency alone established identity continuity.

\subsubsection{Similar Parts, Different Robot}

\begin{figure}[H]
    \centering
    \includegraphics[width=1\linewidth]{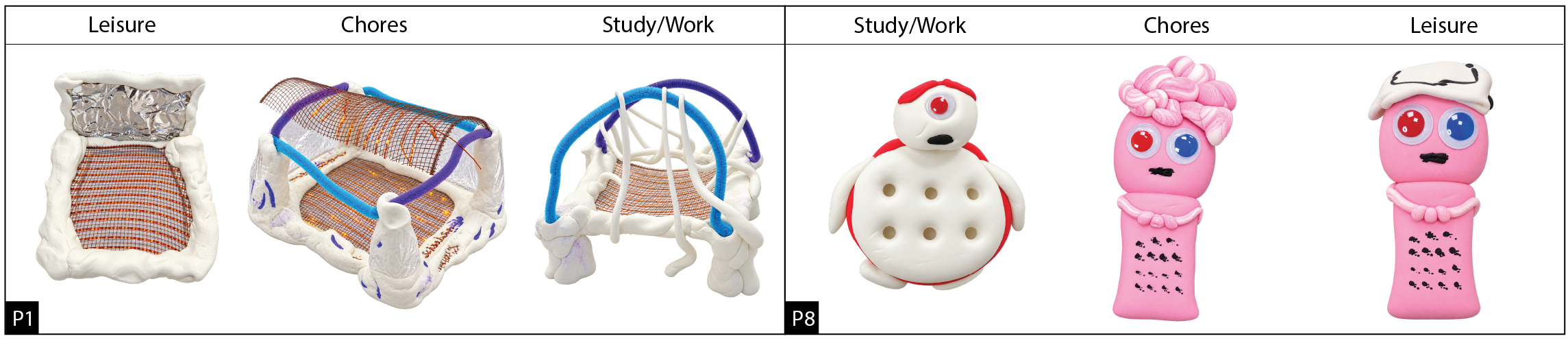}
    \caption{Similar materials and recognizable features did not necessarily produce the same robot. P1 reorganized related components into different task-specific forms and judged them to be different robots based on their purposes. P8 retained visible similarities across configurations but considered them different robots, prioritizing functional anchors over visual similarity.}
    \Description{Two participant panels illustrate physical continuity without identity continuity. P1 uses related white, woven, and structural materials to create three differently shaped configurations for leisure, chores, and study/work. P8 begins with a rounded one-eyed study/work robot and creates two taller pink-bodied configurations for chores and leisure that share facial and bodily features.}
    \label{fig:F_4.2.1}
\end{figure}

Physical continuity did not necessarily lead participants to perceive identity continuity (see \autoref{fig:F_4.2.1}). Some participants reused the same materials, modules, or recognizable structures across scenarios yet still understood the resulting configurations as different robots. What mattered was not simply whether parts remained, but what those parts had been reorganized to become. The same physical resources could support different robot identities when participants saw the resulting configurations as serving fundamentally different purposes or operating in different ways.

P1$_{\text{15/M}}$ deliberately reused instead of replacing his materials across the three scenarios, rearranging the same pieces into different configurations. His explanation captured the distinction directly: \textit{``The pieces are the same, but you build them into different things to fulfill a different task.''} He described each design as a different robot. Material therefore made the designs related, but did not make them one continuing robot. For him, reassembly changed what the shared pieces collectively constituted.

P16$_{\text{15/M}}$ reached a similar idea despite carrying particularly recognizable components across his designs (see \autoref{fig:F_4.1.4}). His chores robot reused the screen from his study/work configuration, and his leisure robot directly reused the head of the chores robot. Nevertheless, he regarded these configurations as different robots because their functions had changed substantially. The persistence of the head and screen was therefore insufficient to hold the configurations together once their ways of acting diverged.

P8$_{\text{16/F}}$ made the role of function still more explicit. She began with a rounded, one-eyed robot for study/work, then created taller pink-bodied configurations for chores and leisure; the latter two shared a similar face and body while changing their upper features. These visible similarities were not what ultimately determined sameness for her. She said that identity depended \textit{``mostly [on] the function.''} A new function could make it a different robot, whereas replacing a part without changing its purpose could preserve identity.

What persisted physically was not always what persisted as identity. When the same components were reorganized around a different purpose, activity, or way of operating, they could become the material basis of another robot. Physical continuity therefore provided one possible connection across configurations, but participants could override that connection when the meaning of the assembled robot changed.

\subsubsection{Different Parts, Same Robot}
\begin{figure}[t]
    \centering
    \includegraphics[width=1\linewidth]{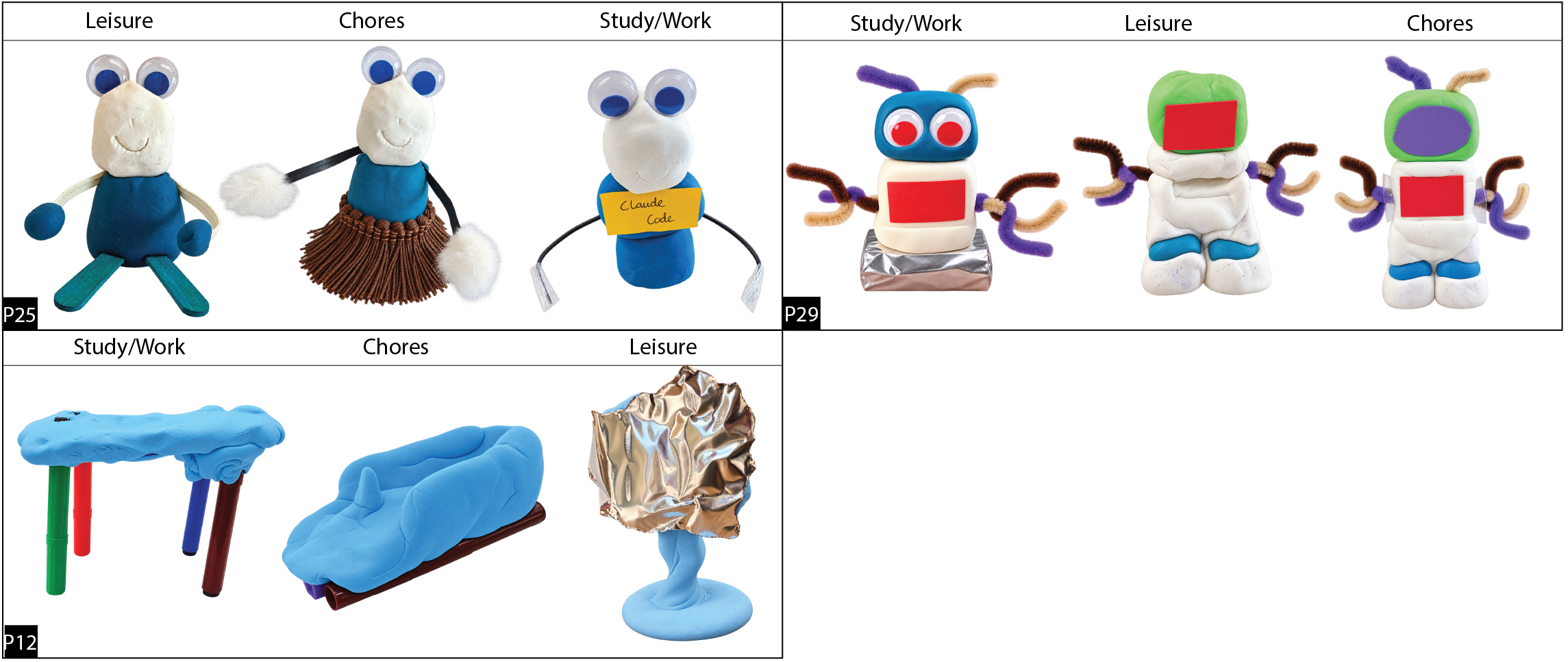}
    \caption{Bodily change did not necessarily produce a different robot. P25, P29, and P12 changed major components across scenarios while retaining selected features they treated as continuity anchors. P29 understood the changing configurations as one continuing robot, describing the robot as a friend wearing different clothes.}
    \Description{Three participant panels show robots whose bodies change substantially across scenarios. P25 keeps a recognizable face and central upper body while changing lower-body and task-specific components. P29 retains a related screen-faced character while changing its head, limbs, and surrounding modules. P12 moves among table-like, cart-like, and screen-like configurations while retaining elements of a shared underlying structure.}
    \label{fig:F_4.2.2}
\end{figure}
The reverse pattern also appeared: substantial bodily change did not necessarily produce a new robot. Participants sometimes removed, replaced, or reorganized major components while continuing to understand the resulting configurations as one robot (see \autoref{fig:F_4.2.2}). In these cases, identity was not tied to preserving the entire embodiment. Instead, participants treated some changes as transformations of an existing robot because something they considered more fundamental continued across them.

P25$_{\text{25/M}}$ located continuity in a smaller part of the body. Across his three configurations, lower-body features and other functional components changed, while the head and central body remained relatively stable. He explained that these persistent elements gave \textit{``some kind of consistency across the three modes,''} but ultimately singled out the face as the part that had to remain: \textit{``the face is the only thing I keep consistent.''} When asked whether changing the head would still leave the same robot, he rejected the idea: \textit{``it’s not my robot anymore.''} For him, this was not simply a visual preference. He compared robot recognition to recognizing people, explaining that when remembering someone, \textit{``you remember the face,''} not their arms or legs. P25$_{\text{25/M}}$ therefore treated many bodily components as replaceable while concentrating identity in one recognizable feature that could carry across those changes.

P29$_{\text{28/F}}$ expressed the same idea through a more relational metaphor. She exchanged substantial modules, including legs for tracks, storage for a dashboard, and different head configurations across scenarios. She still considered it the same robot and explained that the modules made it feel like \textit{``a friend wearing different clothes.''} This metaphor distinguished the robot from the components through which it appeared: legs, tracks, screens, and storage could be treated as changeable exterior configurations. Changing them altered how the robot was equipped, but not who, or what, she understood the robot to be.

P12$_{\text{15/M}}$ similarly moved between an adjustable table for study/work, a mobile cart for chores, and a movable screen for leisure. He acknowledged that the cart was visually less similar than the other two, but still described the set as \textit{``more the same one.''} His explanation pointed toward a smaller physical basis beneath those different forms: \textit{``the chassis and wheels are also the main part because they're the common items in all of them.''}

These cases show that bodily change was not judged by the percentage of material retained. Participants instead distinguished between components that could change around the robot and qualities they understood as carrying the robot through those changes. Modularity could therefore make the robot’s visible body more replaceable than its identity: different embodiments could be understood as configurations of one continuing entity.

\subsection{Identity Anchors: Qualities That Carried the Robot Through Change}
\label{sec:anchors}
We call these qualities \textit{identity anchors}, and they fell into three kinds: \textbf{bodily, functional, and relational}. For some, the anchor was a recognizable part of the body. Others recognized the robot through what it did and, more specifically, how it did it. Still others imagined identity building up through personality, memory, familiarity, and attachment. These qualities often overlapped, but participants placed different weight on them when deciding what could change and what had to remain. These anchors were supported by different forms of evidence: bodily anchors by physical prototypes and participants' explanations of recognizable features; functional anchors by their descriptions of intended roles and imagined behaviors; and relational anchors by their accounts of anticipated personality, memory, familiarity, and attachment.

\subsubsection{Bodily Anchors: Some Parts Carried More of the Robot's Identity Than Others}
\begin{figure}
    \centering
    \includegraphics[width=1\linewidth]{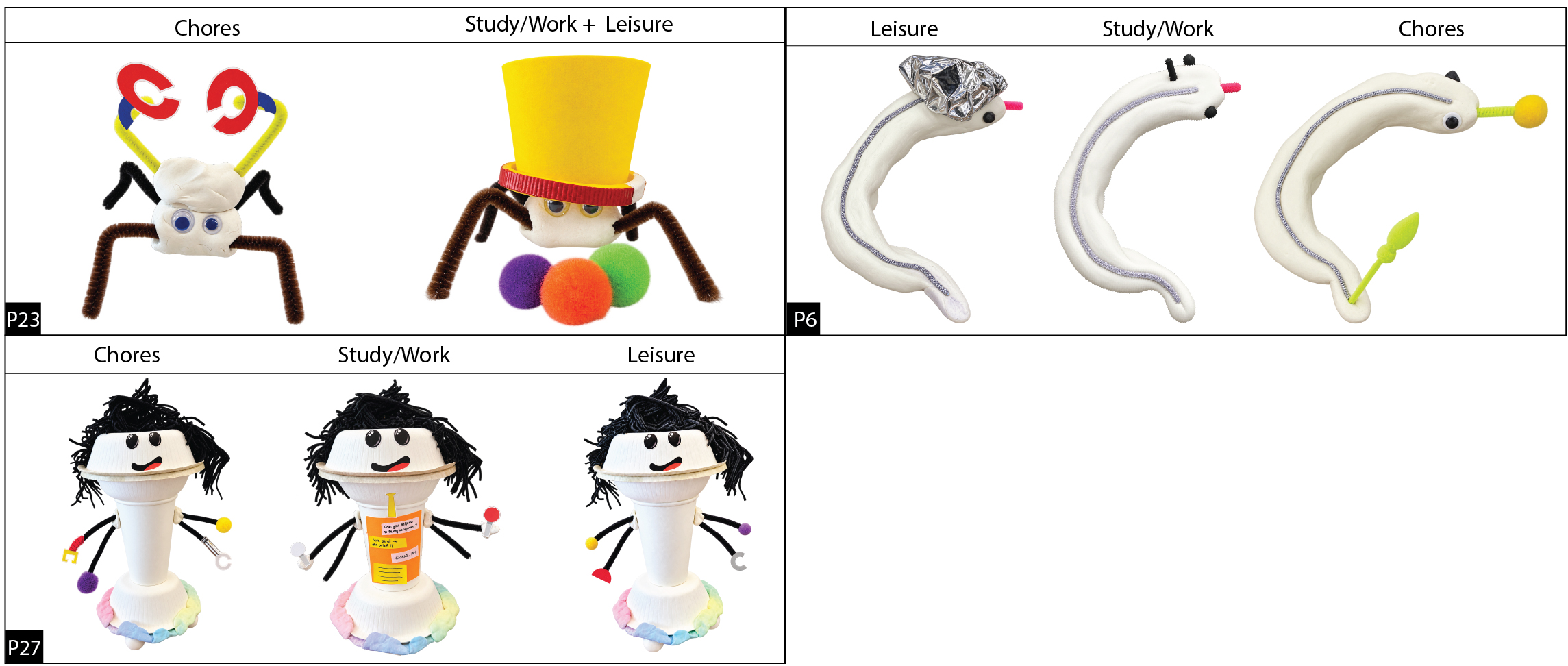}
    \caption{Examples of bodily identity anchors. P23 preserved the body and eyes, P6 retained a recognizable snake-like body, and P27 kept stable facial features while changing task-specific components. P6 and P27 regarded their configurations across the three scenarios as one robot each. P23 identified the body and eyes as important to identity continuity. P27 combined a bodily anchor (face) with a functional one (interaction style).}
    \label{fig:F_4.3.1}
\end{figure}

For some participants, keeping the same robot did not mean keeping the whole body (see \autoref{fig:F_4.3.1}). A few parts mattered much more than others. Faces, screens, and central structures became the features through which a changing robot remained recognizable.

P23$_{\text{26/F}}$'s pet-like robot drew this boundary around the body and eyes. She freely swapped the upper part of her robot and still rated the result nine out of ten for being the same robot. Asked how far that could go, she pointed to the \textit{``body with the eyes as the most non-detachable''} part. Her reason was not simply that the eyes were visually prominent. They made the robot feel like a particular animal or pet. If they changed, she said: \textit{``it might become a new pet.''} The eyes therefore did more than make the configurations look similar. They helped make the changing configurations recognizable as the same particular robot.

Other participants placed that weight elsewhere. P24$_{\text{32/F}}$ named the screen as the part that had to remain for the robot to stay the same robot. The screen also served as the central interface for information from her phone and household devices (see \autoref{fig:F_4.1.3}). P6$_{\text{17/M}}$, whose robot was a snake-like companion, pointed to the main body because it both contained the robot’s processing and preserved its recognizability as the same robot. P19$_{\text{16/M}}$'s account combined a bodily and a functional anchor. His soft octopus body could change shape for different jobs, and he treated its arms as essential because they were recognizable and because they gave the robot its characteristic way of moving and manipulating objects (see \autoref{fig:F_4.1.2a}).

P27$_{\text{23/F}}$ kept the robot’s face stable even while its tools changed substantially. She explained that \textit{``the facial features aren’t changing''} across chores, study/work, and companionship in the social/leisure scenario, because she imagined \textit{``one persona there''} moving between those activities. The tools could come and go, but the same face helped make those configurations feel like one recognizable presence. For her, the face did not carry that persona alone. She also pointed to the robot's interaction style as something that had to stay similar so that the persona was recognizable both in how the robot looked and in how it engaged with her. Changing either would have made it a different robot.

The pattern was therefore not that a fixed percentage of the body had to survive. Participants instead formed a hierarchy among parts. Some could be treated as replaceable equipment, while others carried enough of the robot’s recognizable form that changing them threatened to change which robot it was. A physical component could also support functional continuity. We distinguished these anchors according to the qualities participants associated with identity, rather than treating the components themselves as belonging exclusively to one category.

\subsubsection{Functional Anchors: Identity Could Follow How the Robot Did Things}
\begin{figure}[H]
    \centering
    \includegraphics[width=1\linewidth]{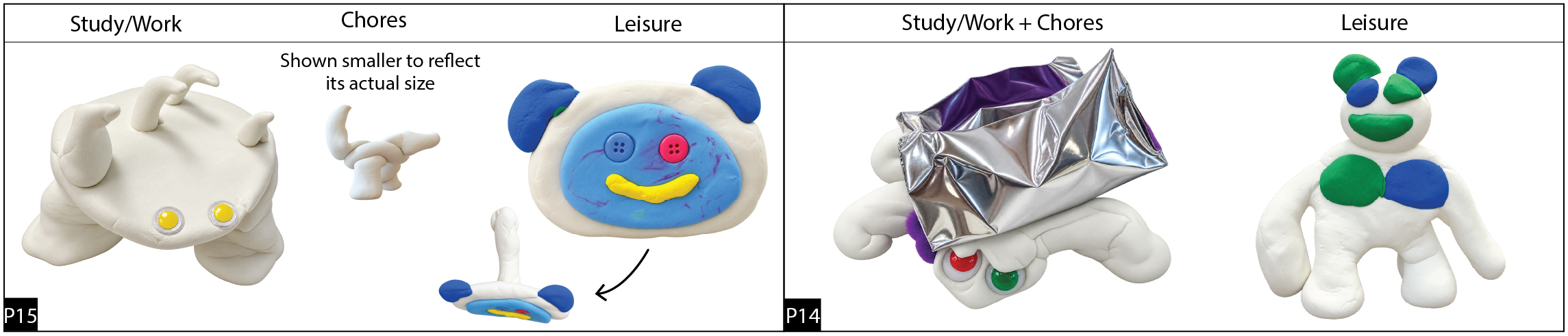}
    \caption{Examples of functional identity anchors. P15 linked configurations through a shared way of moving and acting, while P14 distinguished robots according to their purpose and task-specific tools. Both judged their configurations to be two robots, on functional anchors: way of acting for P15 and purpose for P14.}
    \Description{Two participant panels illustrate continuity based on how a robot acts rather than appearance alone. P15 uses related three-legged and tentacle-like forms for study/work and chores but creates a different screen-centered robot for leisure. P14 groups study/work and chores in one low, tool-oriented configuration and creates a separate upright leisure robot.}
    \label{fig:F_4.3.2}
\end{figure}

Appearance was only one way participants recognized a robot. Others cared about what the robot was for and, in particular, its characteristic way of getting things done (see \autoref{fig:F_4.3.2}). Two robots could pursue similar goals and still feel different, while different tasks could belong to one robot if it approached them in a familiar way.

P15$_{\text{16/M}}$'s study/work and chores configurations used three legs and tentacle-like arms to move through space and retrieve objects. When asked what made them similar, he said it was \textit{``not the task it was trying to do, but the way it does it.''} A robot using suction to retrieve something would feel less like his robot than one that continued to use tentacles and the same three-legged design. His social/leisure robot broke that pattern. It taught children through a stationary screen, voice control, and direct interaction. He explained that if it had used the tentacles to show numbers or interact with children, it might have remained similar; the screen-based approach made it feel separate.

P32$_{\text{26/F}}$ reached the same issue from the opposite direction. She imagined three robots that could share a backend and database, yet still considered them different because they did different things. As she put it, they had the\textit{ ``same back end''} and \textit{``same database,''} but were \textit{``not the same things that they do.''} Shared software could connect the robots, but it did not erase the distinctions created by their different jobs. P14$_{\text{16/M}}$  made a related distinction, tying identity to \textit{``the purpose it was made for''} and the tools that allowed it to fulfill that purpose.

This expands what ``function'' meant in participants’ accounts. It was not only a list of things the robot could do. A robot could also become recognizable through its manner of acting: how it moved, solved a task, interacted, or responded. In some accounts, the goal mattered; in others, the route to that goal mattered more. Functional continuity could therefore sit in both what the robot was there to do and the characteristic way it did it.

\subsubsection{Relational Anchors: Shared History and Attachment Made the Robot Particular}
\label{sec:4.3.3}
\begin{figure}
    \centering
    \includegraphics[width=1\linewidth]{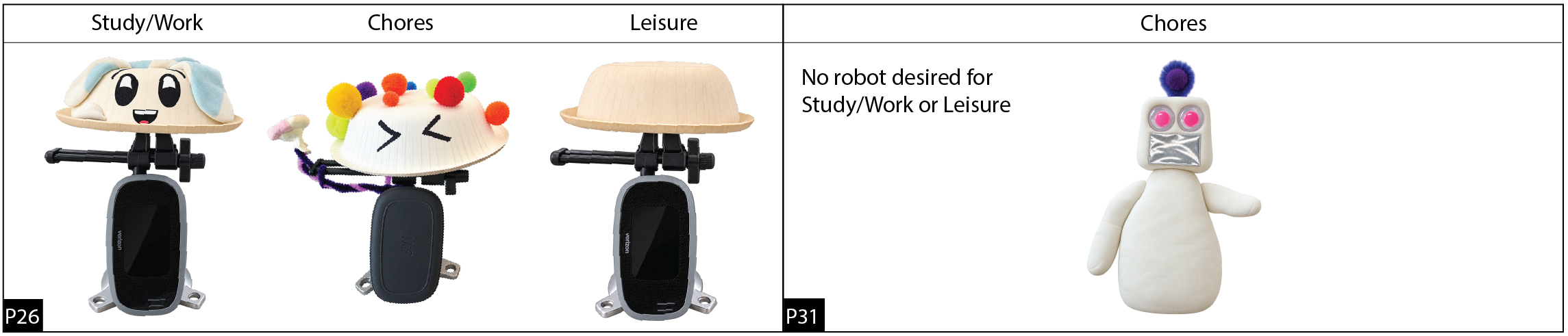}
    \caption{Examples of relational identity anchors. P26 imagined one robot whose changing hats could alter its personality, while P31 located continuity in the program, remembered preferences, and history of a chores robot. P26 described her configurations as a variation of the same robot (relational anchor: personality). P31 anchored on memory and history (relational).}
    \Description{Two participant panels illustrate identity tied to personality and accumulated history. P26 shows the same wheeled mushroom-like robot with different headwear and expressions across study/work, chores, and leisure. P31 did not want a robot for study/work or leisure and designed one white-bodied robot for chores, imagining its program and memories as what would persist over time.}
    \label{fig:F_4.3.3}
\end{figure}

A third way participants conceptualized identity concerned relationships they imagined developing through long-term use (see \autoref{fig:F_4.3.3}). Unlike bodily anchors, these accounts primarily reflected participants’ expectations of future interaction instead of relationships established with functioning robots. Personality, remembered preferences, routines, and attachment were not necessarily visible in the prototype itself. Participants did not imagine this attachment from nothing. Their reasoning drew on familiar experiences of living with everyday objects and technologies: becoming used to them, fitting them into routines, repairing them when they broke, and resisting replacement once they had become familiar. They imagined that robots could acquire the same kind of history through everyday use. An equivalent replacement could perform the same job and still fail to feel like the same robot.

P26$_{\text{27/F}}$ made this tension between function and personality particularly clear. She introduced personality herself during the design activity. Her ``mushroom robot'' could wear different hats associated with different personalities: funny, serious, sarcastic, or curious. The underlying capabilities remained similar: \textit{``from a functionality perspective it’s the same robot,''} while \textit{``it feels like I’m talking to a different companion each time.''} She settled on the middle ground of \textit{``a different variation of the same robot.''} Her hesitation is telling: keeping the same functions was enough to preserve some continuity, but a shift in personality changed the felt identity of the companion. That distinction became more consequential when she imagined owning the robot over time. In response to the repair question, she said that if it broke she would try to repair it because she anticipated becoming emotionally attached to the robot and incorporating it into her daily routine.

P6$_{\text{17/M}}$ anticipated the same kind of attachment when explaining why he would repair his robot: \textit{``you get attached to it because it's a pet snake.'' }Participants anticipated that repairing a robot could preserve a familiar companion rather than merely restore its functionality.

P31$_{\text{33/F}}$ pushed this idea into a narrower relationship with robots. She did not want a robot for study/work or leisure at all; for her, robotic assistance belonged only in household chores. Yet once that chores robot became part of her home, she still imagined continuity accumulating inside it. She planned for her chores robot to change form as it moved between different household tasks. When asked what made it remain the same robot across those changes, her immediate answer was \textit{``the program.''} She raised memory before we asked about it: what mattered was that it would remember her preferences and retain\textit{ ``my history.'' }She saw no reason to wipe that memory, and keeping it mattered to her both because of emotional attachment and because those preferences were simply useful. She did not imagine the robot as an all-purpose companion. Even a robot valued mainly for practical household work could become personal once it carried a history specific to its user.

Relational anchors added time to the question of robot identity. A robot could become particular because it had learned the user, settled into routines, developed a familiar personality, or simply become something the user cared about. Unlike a face or a body part, these qualities could not be built into the prototype at the outset. Participants imagined that these qualities would develop through repeated interaction, although whether and how they would shape identity continuity in actual use remains to be investigated. We also asked every participant to imagine the robot keeping its body but losing its memories and personality. We treat answers to this question as prompted. The relational accounts reported above were given before this question, except where we note otherwise.

The three kinds of identity anchors did not always point in the same direction. A familiar body could remain while its behavior became unfamiliar. A body could change while the same interaction style or program carried forward. Function could stay stable while a new personality made the robot feel like a different companion. Modularity made these layers easier to pull apart. Once body, behavior, and accumulated history could change independently, participants revealed which qualities they treated as replaceable and which ones made the robot this particular robot (Table~\ref{tab:cross-case}).

\begin{table}[htbp]
\centering
\caption{Cross-case comparison of reconfiguration strategies, identity judgments, and identity anchors across illustrative cases. The table presents selected identity anchors rather than exhaustive participant-level coding. The overall distribution is reported in Table ~\ref{tab:anchor-distribution}.}
\label{tab:cross-case}
\small
\setlength{\tabcolsep}{5pt}
\renewcommand{\arraystretch}{1.3}

\begin{tabular}{
    p{0.22\linewidth}
    p{0.06\linewidth}
    p{0.14\linewidth}
    p{0.45\linewidth}
}
\toprule
\textbf{Reconfiguration Strategy} &
\textbf{PID} &
\textbf{Identity Judgment} &
\textbf{Identity Anchors} \\
\midrule

One persistent robot
& P28 & One robot
& Functional: consistent underlying purpose \\

\midrule

One reconfigured robot
& P25 & One robot
& Bodily: face \\

& P27 & One robot
& Bodily and functional: facial features and interaction style \\

\midrule

Two-plus-one
& P15 & Two robots
& Functional: characteristic way of acting \\

& P10 & Two robots
& Functional: practical assistance versus entertainment \\

\midrule

Three separate robots
& P16 & Three robots
& Functional: distinct functions despite shared components \\

& P32 & Three robots
& Functional: distinct purposes despite shared personality 
and backend \\

\midrule

Single-scenario exception
& P31 & One robot (chores only)
& Relational: memory, preferences, and shared history \\

\bottomrule
\end{tabular}
\end{table}

\section{Discussion}

\subsection{Identity Anchors: Modular Robot Identity as a User-Drawn Boundary}

Across the findings, participants judged whether a reconfigured robot was still the same robot by following one or more qualities through the change. We have called these qualities identity anchors. An anchor is not an intrinsic property of a robot, but a quality that a participant treats as central to its identity. Building on prior work on robot identity \cite{bransky2026designing}, we use identity anchors to explain how participants prioritized, combined, or navigated tensions among different qualities when judging whether a reconfigured robot remained the same. Bransky et al.'s Identity Design Framework gives designers principles such as recognisability, behavioural consistency, and memory, and leaves identity continuity across embodiments as an open question \cite{bransky2026designing}. Our findings address that question from the user's side: participants followed one or more of these qualities and let the others change, and different participants followed different ones. \citet{chen2026robots} also used modular robot co-design, and asked participants to imagine the same robot across life stages. Our participants judged for themselves whether their configurations were one robot, and sixteen judged that they were more than one.

Our findings extend HRI work on robot identity by showing where the boundary of ``one robot'' comes from when a robot changes piece by piece. Prior work has established that identity need not be tied to a single body: a social presence can move between bodies \cite{luria2019re, lee2021robo, laity2025robot}, and one body can host several identities \cite{moore2026meet}. In these studies, however, the relationship between identity and embodiment is established as part of the study scenario. Our activity initially encouraged participants to consider adapting one robot across contexts, but they could also design separate robots and explain whether their configurations represented one or multiple robot identities. Their judgments allowed us to examine how they drew identity boundaries across physical reconfiguration.

As Section~\ref{sec:mismatch} illustrates, participants’ judgments of identity continuity depended less on the amount of material preserved than on the identity-relevant qualities they expected to remain. This follows a long-standing finding in the psychology of similarity: whether two things are judged the same depends on the salience of the features they share rather than on the size of the overlap between their feature sets \cite{tversky1977features}. Our findings suggest that a related logic may inform how people conceptualize the identity of one robot across successive configurations. Unlike visual consistency in product design, which can make different products recognizably related, identity continuity here concerned whether participants regarded changing configurations as the same individual robot.

\citet{jackson2021design} argue that identity, mind, and body need not stand in a one-to-one relationship. Our findings add that the mapping among them is not only loose \cite{koay2016prototyping, moore2026meet} but is drawn by the person doing the recognizing. Participants could make opposite judgments about comparable forms of reconfiguration because they were anchoring on different things. P32$_{\text{26/F}}$ held that robots sharing one personality and one backend were still different robots because their tasks differed, while P26$_{\text{27/F}}$ held that a robot with the same functions but a new personality had become a different companion. Their contrasting judgments show that neither computational nor functional continuity alone determined where participants drew identity boundaries.

This has a consequence for how modular and reconfigurable systems are studied. Work on modular robots has largely asked what configurations are possible and what they can do \cite{seo2019modular, yim2000polybot, yim2007modular, sproewitz2009roombots, moreno2017emerge, chen2026robots}. Our findings suggest that each reconfiguration also carries an implicit claim about whether the result is still the same robot, and that users evaluate this claim using anchors that the system designer may not have anticipated. A reconfiguration that is trivial from an engineering standpoint, such as swapping a head module, was expected by some participants to end an identity, while a reconfiguration that replaces most of the body could leave it intact. Which qualities matter to identity is therefore not something designers can assume in advance. We take up what this means for the anchors themselves in the next section, and for design in Section~\ref{sec:implications}.

\subsection{When Anchors Come Apart Under Modular Reconfiguration}

Our central argument in this section is that modular reconfiguration separates the three identity anchors from one another, and that once separated they behave differently. In a robot with a fixed body, the three kinds of anchors tend to move together: the bodily anchor in the face a user recognizes, the functional anchor in the way the robot moves and responds, and the relational anchor in the history it has accumulated all belong to one object that either stays or goes. Prior work on robot identity has accordingly studied appearance, behavior, and familiarity as aspects of one recognizable robot \cite{walters2008avoiding, abubshait2017you, mcginn2019can, van2025role, lee2006can, mollahosseini2018role}. Modular reconfiguration pulls them apart, in the way that re-embodiment separates a social presence from any one body \cite{luria2019re} but at a finer grain. A head module can be replaced while the program stays; a body can be rebuilt while the way of moving stays; a personality can be swapped while every physical part and every function stays. Our participants were repeatedly put in the position of deciding what happened to the robot when this occurred, and their answers reveal three differences among the anchors: where they come from, how much change they can absorb, and how they produce the boundaries of ``one robot'' reported in Section~\ref{sec:4.1strategies}.

First, the anchors differ in where they come from. Bodily and functional anchors can be built into a robot at the start. A designer can give a robot a distinctive face, a chassis that persists across configurations, or a characteristic manner of moving, and participants identified these qualities in their prototypes and imagined behaviors. Some relational anchors, especially shared history, familiarity, and attachment, cannot be installed. Participants anticipated these qualities developing through experiences with their robots over time (Section~\ref{sec:4.3.3}). These expectations were projected forward from experience with other objects and technologies that had become familiar over time \cite{abendschein2022novelty, leite2013social}. Part of a modular robot's identity may therefore lie outside its designer's control. Participants expected it to be produced in use, and in their accounts it belongs as much to the relationship as to the robot, consistent with accounts of robot identity as emerging through interaction without residing in the artifact \cite{jackson2021design, dobrosovestnova2024towards, whittaker2021designing}. One consequence is that the same reconfiguration might be interpreted differently at different stages of a human-robot relationship, a possibility that warrants longitudinal investigation.

Second, the anchors differ in how much change they can absorb, and users do not agree on the ordering. Participants differed in how much bodily change they considered compatible with identity continuity. P29$_{\text{28/F}}$ accepted substantial bodily changes while imagining the robot as the same friend, whereas P25$_{\text{25/M}}$ treated its face as essential to continuity. P23$_{\text{26/F}}$ similarly emphasized the body and eyes, while P27$_{\text{23/F}}$ considered both facial features and interaction style necessary. Although 21 participants designed robots with recognizable facial features, only four (P4, P23, P25, and P27) explicitly identified the face or eyes as identity anchors. These contrasting judgments show that participants differed in which anchors they prioritized and whether continuity depended on one or multiple qualities. The anchors therefore do not form a stable hierarchy across users. Their relative importance shaped which changes participants accepted as part of the same robot.

Third, the arrangement of anchors explains how participants drew different boundaries around ``one robot''. All twelve participants who maintained one robot through physical reconfiguration identified bodily anchors, whereas all five who conceptualized three separate robots identified functional anchors. Three of the latter also identified bodily anchors (Table~\ref{tab:anchor-distribution}). These overlapping patterns suggest that identity judgments cannot be explained by the presence of one anchor type alone. Participants who built three robots could prioritize functional differences over physical or computational continuity, as for P32$_{\text{26/F}}$. The two-plus-one pattern illustrates how an anchor could support continuity across some scenarios but not others, as when P10$_{\text{17/M}}$'s task-oriented robot could not stretch to a dance battle. These comparisons suggest that participants drew identity boundaries according to which qualities they prioritized and whether those qualities could remain consistent across scenarios.

\subsection{Identity Continuity as a Consideration for Sustainable Modularity}
\label{sec:sustainability}

The case for modular robots is partly a sustainability case. A robot whose parts can be exchanged does not have to be wholly discarded when one part fails or when the owner's needs change. Modularity has been framed as a route to repair and longer product lifetimes \cite{gabor2025hugo, cordie2024enabling, chen2025sustainable}. Our findings suggest that this promise may involve considerations beyond technical repairability, including whether users wish to preserve the identity of a particular robot. When discussing hypothetical repair decisions, some participants anticipated preferring repair over replacement because of their attachment to a particular robot. This is consistent with prior work on attachment to everyday objects and technologies, which suggests that accumulated personal history and familiarity may motivate their continued use and preservation \cite{abendschein2022novelty, leite2013social}.

The replaceability of modular components may also introduce tensions between repairability and identity continuity. Reconfiguration and replacement may involve similar physical operations but carry different implications for identity. As illustrated by P25$_{\text{25/M}}$ and P23$_{\text{26/F}}$, replacing an identity-relevant component could be interpreted as a change of robot rather than a repair of the same one. This concern extends beyond robots to things that people consider cherished, sacred, or heirloom objects \cite{odom2009understanding,jung2011deep,pan2012re}. Viewed through the lens of identity anchors, attachment to such objects may help explain why people wish to preserve particular qualities or components while remaining open to changes elsewhere. Making components technically replaceable may therefore not ensure that users are willing to replace them.

Participants imagined substantial reconfiguration while preserving qualities they considered essential to continuity. Modularity could also offer opportunities for reuse across multiple robot identities. P32$_{\text{26/F}}$'s three robots shared a backend and a personality, while P16$_{\text{15/M}}$'s shared a head and screen. This echoes arguments for modularity as reuse across products \cite{ethiraj2004modularity}. This possibility also resonates with Alexander's notion of \emph{structure-preserving transformation} \cite{alexander_nature_2002}, in which change can occur without necessarily losing what is considered essential.

Our study did not examine actual repair decisions, long-term use, or product lifetimes. Such decisions also involve practical considerations, including cost, reliability, functionality, and the availability of replacement components. Whether and under what conditions preserving identity anchors could contribute to repair, reuse, and longer product lifetimes warrants future investigation.

\subsection{Design Implications for Identity-Preserving Modularity}
\label{sec:implications}

The preceding sections argue that a modular robot's identity rests on anchors that users choose, that reconfiguration can separate these anchors, and that preserving these anchors may matter to users' anticipated repair and replacement decisions. A modular system that treats every module as equally exchangeable ignores all three points. We therefore propose that reconfiguration and identity continuity be handled as separate design concerns: a system could make it possible to change almost everything while making it hard to change the wrong thing by accident. Four implications follow, each resting on a pattern in our findings; Table~\ref{tab:implications} summarizes them.

\begin{table*}[t]
\caption{Design implications for identity-preserving modularity, the findings they rest on, and the anchors they address.}
\label{tab:implications}
\small
\renewcommand{\arraystretch}{1.25}
\begin{tabular}{
  >{\raggedright\arraybackslash}p{0.22\textwidth}
  >{\raggedright\arraybackslash}p{0.30\textwidth}
  >{\raggedright\arraybackslash}p{0.10\textwidth}
  >{\raggedright\arraybackslash}p{0.30\textwidth}
}
\toprule
\textbf{Implication} & \textbf{Finding it rests on} & \textbf{Anchors} & \textbf{Example design moves} \\
\midrule
Let users designate their anchors &
Participants located identity in different parts: face (P25), body and eyes (P23), screen (P24), chassis (P12), program (P31). Across the sample, 14 participants identified multiple types of anchors, suggesting that a single predetermined anchor may not accommodate all identity judgments. (Sections~\ref{sec:mismatch}, \ref{sec:anchors}). &
All &
Explicit anchor marking at setup or after use; inference from naming, decorating, or refusing to swap; warnings before exchanging a marked module. \\
\addlinespace
Build anchors to outlast the modules around them &
Participants accepted or anticipated bodily changes when identity-relevant qualities were preserved, such as the interface and chip (P2) or personal history (P31); changing a face or eyes was anticipated to disrupt identity continuity (P25, P23) (Section~\ref{sec:mismatch}). &
Relational, bodily &
Preferences, history, and personality stored in a persistent, movable component; anchor modules serviceable in place and reproducible if replaced. \\
\addlinespace
Carry continuity through the moment of reconfiguration &
Continuity was judged through how the robot was imagined to act after change: tentacles and gait (P15), interaction style (P27) (Section~\ref{sec:anchors}). &
Functional &
Stable voice and interaction style across configurations; acknowledge the previous configuration; resume routines rather than re-onboard. \\
\addlinespace
Let one set of modules carry more than one robot, and make identity change deliberate &
Sixteen participants split scenarios into separate robots; shared backend did not make one robot (P32); a personality change made a different companion (P26) (Sections~\ref{sec:4.1strategies}, \ref{sec:anchors}). &
Functional, relational &
Multiple named identities over shared hardware and software; an explicit ``keep this robot or start a new one'' choice at the point of change. \\
\bottomrule
\end{tabular}
\end{table*}

\paragraph{\textit{\textbf{Let users designate their anchors.}}} Participants disagreed about which part carried the robot's identity (Table~\ref{tab:implications}), and no fixed designation would have served all of them. A modular system could therefore allow the user to mark which modules or qualities are anchors for them, and treat those elements differently from the rest. Marking could be explicit, as a setting during setup or after a period of use, or inferred from which components the user names, decorates, or refuses to swap. Because anchors may change over time or come into conflict, systems could allow users to revise their designations and decide which qualities to prioritize during reconfiguration. These designs could help the system identify which exchanges are routine and which risk ending the robot the user knows, and could warn, confirm, or preserve accordingly.

\paragraph{\textit{\textbf{Build anchors to outlast the modules around them.}}} Once an anchor is known, it could be the most durable and most portable part of the system. For relational anchors this means that preferences, interaction history, and personality live in a component that persists across reconfigurations and can move to a new body when one is needed, as re-embodiment research has shown a social presence can \cite{luria2019re}; P31$_{\text{33/F}}$ anticipated accepting bodily changes provided that the robot retained her preferences and personal history. For bodily anchors, such as P25$_{\text{25/M}}$'s face or P23$_{\text{26/F}}$'s eyes, it means the opposite of the usual modular priority \cite{gabor2025hugo, cordie2024enabling}: the anchor module could be serviceable in place, and where replacement is unavoidable, reproducible so that the new face is the same face. Design effort that makes an anchor easy to detach is, for such users, effort spent making the robot easy to lose.

\paragraph{\textit{\textbf{Carry continuity through the moment of reconfiguration.}}} Participants judged continuity partly through how they imagined the robot would act after reconfiguration (P15$_{\text{16/M}}$'s tentacles, P27$_{\text{23/F}}$'s interaction style). A reconfigured robot that returns with a reset voice, a fresh onboarding flow, or no memory of the previous configuration may disrupt perceived identity continuity, even when other qualities persist. Systems could acknowledge the previous configuration, keep voice and interaction style stable, and resume routines rather than restart them. The moment of reconfiguration is where the user decides whether the anchor held, and the system can make that decision easier or harder.

\paragraph{\textit{\textbf{Let one set of modules carry more than one robot, and make identity change deliberate.}}} Sixteen participants conceptualized multiple robots across the three scenarios, and P32$_{\text{26/F}}$ imagined three robots on one backend. Modular systems could accommodate this rather than assume a single continuing identity: modules can be shared across robots the user regards as different, each with its own name, personality, and anchor, while hardware and software are reused underneath. The same mechanism could accommodate ambiguous identity judgments, such as P26$_{\text{27/F}}$'s account of her hat-swapping companion. A system that knows its anchors can offer a clear choice at the point of change (keep this robot and add a capability, or start a new one) instead of letting that choice be made implicitly by whichever module the user happened to swap.

\subsection{Limitations and Future Work}

Several limitations bound what our findings can claim. First, participants imagined rather than experienced long-term use. The relational anchors we report, and the hypothetical repair preferences that followed from them, were projections from a craft prototype made in under two hours. Participants drew on experience with other objects and technologies to make these projections. We therefore do not know whether attachment to an actual modular robot would form as they expected, or whether an anchor identified during design would remain important through long-term use. Participants also judged robots they had designed themselves, so they knew which parts had been kept or changed and why. Their judgments may differ from those of someone who meets a reconfigured robot without that knowledge.  Second, the material kit was designed to make physical reconfiguration easy to explore, not to study the effects of materiality itself. These materials do not reproduce the weight, durability, texture, mechanics, or manufacturing constraints of materials that might be used in an actual robot. We also did not systematically vary material properties or hold robot form and function constant across materials, so our study cannot separate the influence of material from the form, component, or function it was used to represent. We therefore treated the materials as proxies for participants’ intended robot forms and components and do not make claims about how particular material properties shape identity continuity. Third, our sample was drawn from one university community, and gender was confounded with age group: the teenagers were almost all male and the adults almost all female. We treated age and workshop group as context rather than as variables, but we cannot rule out that the patterns we describe are shaped by who was in the room. Fourth, we used three scenarios chosen to span everyday life; other scenarios, such as care work or shared use by a household, might surface anchors we did not see. Because participants chose the scenario order, the first configuration may also have anchored how they judged later ones. Our exploratory comparison cannot establish causal order effects because scenario order was neither randomized nor counterbalanced.

These limitations point to the work that should follow. The most direct next step is a longitudinal deployment of a robot that can actually be reconfigured, in which anchors are observed forming, holding, and breaking in use. Such a study could test the asymmetry we propose between anchors that can be designed in and anchors that accumulate, and could examine whether the ordering among anchors shifts as a robot ages. A second line of work concerns the design implications in Section~\ref{sec:implications}: whether users can and will designate anchors, whether a system that carries continuity through reconfiguration is experienced as the same robot, and whether protecting anchor modules changes repair and replacement decisions. Finally, our participants judged identity alone. Robots in homes are shared, and the members of a household may anchor on different things; how a modular robot remains one robot for several people at once is a question our single-user workshops could not raise.

\section{Conclusion}

Modularity offers opportunities for robots to adapt as needs change and potentially last longer through component-level repair. This paper examined what that promise assumes: that a robot which keeps changing can remain the same robot. Through materials-based co-design workshops with 34 participants who designed and reconfigured robot concepts across study/work, chores, and social/leisure scenarios, we found that participants' judgments of robot identity were not determined by how much material persisted. The same parts could become a different robot and a largely rebuilt body could remain the same one. Participants drew these boundaries according to the qualities they prioritized as identity anchors: in a recognizable part of the body, in what the robot did and how it did it, or in the personality, memory, and history participants anticipated it might accumulate through use. Modular reconfiguration allowed participants to conceptualize these anchors separately, combine them, or navigate tensions between them. They differ in whether they can be designed in or only lived into, raising questions about how their importance might evolve through long-term use. We have argued that identity continuity is a potential consideration for sustainable modularity, and we have proposed design directions that explore how modular systems might allow users to designate their anchors, build those anchors to outlast the modules around them, carry continuity through reconfiguration, and allow one set of modules to serve more than one robot. Whether these approaches would influence actual repair decisions and product longevity remains a question for future research. Making a robot easy to change is largely an engineering problem. Making it easy to change while remaining the robot someone knows is the problem modular design now has to take on.

%\section{Acknowledgment}
%This work was partially supported by the NSF Science and Technology Center on Human-Robot Co-adaptation (OIA-2535195).

\bibliographystyle{ACM-Reference-Format}
\bibliography{references}

\appendix
\onecolumn
\section{Qualitative Coding Framework}
\label{appendix:codebook}

Table~\ref{tab:identity_codebook} presents the coding categories, definitions, coding criteria, and representative transcript excerpts.

Identity classifications were based on participants' own judgments of continuity. Multiple identity-anchor codes could be applied when participants associated more than one quality with the same robot's identity. For example, P24's screen served as an information interface, but we treated it as a bodily anchor because she identified the component itself as important to continuity. In contrast, P15's tentacles and three-legged structure were physical components, but his explanation emphasized their characteristic way of acting, so we interpreted this account primarily as functional.

\begingroup
\footnotesize
\setlength{\tabcolsep}{4pt}
\renewcommand{\arraystretch}{1.2}
\setlength{\LTcapwidth}{\linewidth}
\begin{longtable}{@{}>{\raggedright\arraybackslash}p{0.16\linewidth}>{\raggedright\arraybackslash}p{0.19\linewidth}>{\raggedright\arraybackslash}p{0.34\linewidth}>{\raggedright\arraybackslash}p{0.25\linewidth}@{}}
\caption{Qualitative coding framework for modular robot identity and continuity. The table presents coding categories, initial codes, coding criteria, and representative transcript excerpts.}
\label{tab:identity_codebook}\\
\toprule
\textbf{Theme / Category} & \textbf{Initial Codes} & \textbf{Definition and Coding Rules} & \textbf{Representative Transcript Excerpt}\\
\midrule
\endfirsthead
\multicolumn{4}{@{}l}{\textit{Table~\thetable\ continued from previous page}}\\
\toprule
\textbf{Theme / Category} & \textbf{Initial Codes} & \textbf{Definition and Coding Rules} & \textbf{Representative Transcript Excerpt}\\
\midrule
\endhead
\midrule
\multicolumn{4}{r@{}}{\textit{Continued on next page}}\\
\endfoot
\bottomrule
\endlastfoot
\rowcolor{gray!15}
\multicolumn{4}{@{}l@{}}{\textbf{1. Robot Identity Judgments}}\\[3pt]
\textbf{Same Robot} & Continuing identity; one robot; multiple modes & Participant explicitly considers configurations to represent the same robot. Shared components alone do not establish identity continuity. & \textit{``still the same one''} (P28); \textit{``same UI, same chip''} (P2)\\
\addlinespace[5pt]
\textbf{Different Robots} & Separate identities; different robots; distinct purposes & Participant identifies configurations as different robots, even when components or software are shared. Classification follows the participant's explanation. & \textit{``even though it shares some of the same components''} (P16); \textit{``The pieces are the same, but you build them into different things to fulfill a different task.''} (P1)\\
\addlinespace[5pt]
\textbf{Ambiguous Continuity} & Variation; uncertain identity; mixed judgments & Participant describes configurations as variations of one robot or expresses uncertainty about continuity. & \textit{``a different variation of the same robot''} (P26)\\
\addlinespace[8pt]
\rowcolor{gray!15}
\multicolumn{4}{@{}l@{}}{\textbf{2. Reconfiguration and Physical Continuity}}\\[3pt]
\textbf{Retained Embodiment} & Persistent form; multifunctionality; different modes & The overall embodiment remains largely stable across scenarios. Different functions are supported through existing capabilities or minor additions. & \textit{``universal robot''; ``different modes''} (P9); \textit{``mostly... digital features would change''} (P28)\\
\addlinespace[5pt]
\textbf{Component Reconfiguration} & Adding parts; removing parts; exchanging tools; rebuilding & Participant adds, removes, replaces, or rearranges components between scenarios. Physical changes are recorded independently of identity judgments. & \textit{``the main body didn't change, just... certain features changed''} (P21); \textit{``you take off the wheels, and then you can add a pipe''} (P13)\\
\addlinespace[5pt]
\textbf{Physical--Identity Divergence} & Shared parts, different identity; different parts, same identity & Physical continuity and perceived identity do not align. Coding requires evidence of configuration changes and the participant's identity judgment. & \textit{``The pieces are the same, but you build them into different things to fulfill a different task.''} (P1); \textit{``the face is the only thing I keep consistent''} (P25)\\
\addlinespace[8pt]
\rowcolor{gray!15}
\multicolumn{4}{@{}l@{}}{\textbf{3. Identity Anchors}}\\[3pt]
\textbf{Bodily Anchor} & Face; eyes; screen; main body; chassis & Recognizable physical features considered important to identity continuity. Include when participants link a feature to whether the robot remains the same. Exclude features mentioned only as task equipment. & \textit{``the face is the only thing I keep consistent''} (P25); \textit{``body with the eyes as the most non-detachable''} (P23)\\
\addlinespace[5pt]
\textbf{Functional Anchor: Purpose} & Intended purpose; task identity; robot role & The robot's intended purpose or role determines perceived continuity. Include when participants connect identity to what the robot is designed to do. & \textit{``the purpose it was made for''} (P14); \textit{``mostly [on] the function''} (P8)\\
\addlinespace[5pt]
\textbf{Functional Anchor: Way of Acting} & Movement; manipulation; interaction style; behavior & Characteristic ways of performing tasks are important to identity continuity. Similar tasks may be judged differently when the manner of acting changes. & \textit{``not the task it was trying to do, but the way it does it''} (P15); \textit{``look like anything for its different jobs''} (P19)\\
\addlinespace[5pt]
\textbf{Relational Anchor: Personality} & Personality; companion identity; social character & Participant associates identity with personality or anticipated social character. Personality changes may affect perceived continuity even when functions remain stable. & \textit{``it feels like I'm talking to a different companion each time''} (P26); \textit{``a different variation of the same robot''} (P26)\\
\addlinespace[5pt]
\textbf{Relational Anchor: Memory and History} & Remembered preferences; personal history; familiarity & Participant considers memory, preferences, or accumulated history important to identity continuity. Distinguish anticipated continuity from experience with a functioning robot. & \textit{``the program''} (P31); \textit{``my history''} (P31)\\
\addlinespace[5pt]
\textbf{Relational Anchor: Attachment} & Anticipated attachment; care; repair; familiarity & Participant anticipates that an emotional relationship will influence preservation or repair decisions. Repairability alone is insufficient without relational evidence. & \textit{``you get attached to it because it's a pet snake''} (P6); \textit{``an emotional attachment with this robot''} (P26)\\
\addlinespace[8pt]
\rowcolor{gray!15}
\multicolumn{4}{@{}l@{}}{\textbf{4. Overlapping and Conflicting Anchors}}\\[3pt]
\textbf{Combined Anchors} & Multiple identity qualities; body and interaction; combined continuity & Multiple qualities contribute to the same identity judgment. Apply multiple anchor codes when each is supported by the participant's explanation. & \textit{``the facial features aren't changing''} (P27); \textit{``one persona there''} (P27)\\
\addlinespace[5pt]
\textbf{Conflicting Anchors} & Stable function, changed personality; competing continuity judgments & Different identity qualities suggest different judgments. Record how participants weigh these qualities and whether the resulting judgment remains ambiguous. & \textit{``from a functionality perspective it's the same robot''} (P26); \textit{``it feels like I'm talking to a different companion each time''} (P26)\\
\end{longtable}
\endgroup

\subsection{Coding Overlapping Identity Anchors}

Identity-anchor codes were applied based on the qualities participants explicitly associated with continuity. A component could serve several functions without necessarily constituting multiple identity anchors.

When participants identified multiple qualities as important to continuity, the corresponding anchor codes could overlap. For example, P27 emphasized both stable facial features and interaction style. P26 illustrated a tension between functional continuity and differences in perceived personality.

These distinctions supported our examination of how participants prioritized, combined, or weighed different qualities when judging whether a reconfigured robot remained the same.

\subsection{Cross-Case Distribution of Starting Scenarios and Identity Anchors}
\label{appendix:anchor-distribution}

Table~\ref{tab:anchor-distribution} summarizes starting scenarios and identity-anchor distributions across reconfiguration strategies. Counts represent participants rather than individual coded excerpts.

\begin{table}[H]
\centering
\small
\setlength{\tabcolsep}{5pt}
\caption{Cross-case distribution of starting scenarios and identity anchors across reconfiguration strategies. Panel A excludes P31, who designed a robot for chores only. In Panel B, anchor categories are non-exclusive, and P11 provided insufficient evidence for anchor classification.}
\label{tab:anchor-distribution}
\begin{tabular}{lrrrrrr}
\toprule
 & Persistent & Reconfigured & Two-plus-one & Three separate & P31 & Total \\
\midrule
\multicolumn{7}{l}{\textbf{A. Starting scenarios ($N=33$)}} \\
\addlinespace[3pt]
Study/Work & 0 & 7 & 2 & 4 & -- & 13 \\
Chores & 0 & 1 & 3 & 0 & -- & 4 \\
Leisure & 0 & 3 & 1 & 1 & -- & 5 \\
Study/Work + Chores & 0 & 0 & 3 & 0 & -- & 3 \\
Study/Work + Leisure & 0 & 0 & 2 & 0 & -- & 2 \\
All three scenarios & 5 & 1 & 0 & 0 & -- & 6 \\
\textbf{Total} & 5 & 12 & 11 & 5 & -- & 33 \\
\midrule
\multicolumn{7}{l}{\textbf{B. Identity anchors ($N=34$)}} \\
\addlinespace[3pt]
Bodily & 1 & 12 & 4 & 3 & 0 & 20 \\
Functional & 3 & 5 & 8 & 5 & 0 & 21 \\
Relational & 1 & 3 & 3 & 0 & 1 & 8 \\
\bottomrule
\end{tabular}
\end{table}

\section{Workshop and Interview Guide}
\label{appendix:interview_guide}

This appendix summarizes the scenario prompts, worksheet questions, and semi-structured interview guide used in the co-design workshops.

\subsection{Introduction and Scenario-Based Design}

Participants were introduced to modular robots as robots whose components could be added, removed, rearranged, repaired, or replaced. They explored the materials and connectors before beginning the design activity.

The activity initially encouraged participants to consider how the same robot could be reconfigured across three everyday scenarios. Participants could keep their configurations unchanged, modify existing components, or create interchangeable modules. They were not required to maintain one robot identity and could design separate robots if they preferred.

Participants completed three design rounds, approximately 8--10 minutes each, using the following scenario prompts in their chosen order:

\begin{itemize}
    \item \textbf{Study/Work:} Imagine that this robot is used during studying, creative work, reading, or working. Please adapt the robot to fit this situation.
    \item \textbf{Chores:} Imagine that this robot is used during everyday chores or practical tasks. Please adapt the robot to fit this situation.
    \item \textbf{Social/Leisure:} Imagine that this robot is used during relaxation, entertainment, play, or social activities. Please adapt the robot to fit this situation.
\end{itemize}

\subsection{Worksheet Questions}

Participants documented their designs after each scenario. The worksheet included the following questions:

\begin{enumerate}
    \item What functions does your robot have?
    \item What made you choose these materials?
    \item What are the main parts of your design?
    \item How would you interact with it here (e.g., touch, voice, gesture, or minimal interaction)?
\end{enumerate}

\subsection{Reflection and Interview}

After completing the design activity, participants took part in a semi-structured interview lasting approximately 15-25 minutes. The guide covered the following questions, with follow-up questions based on participants' responses.

\medskip
\noindent\textbf{Design Walkthrough}
\begin{enumerate}
    \item Can you show me your robot and tell me about it?
    \item What did you change for this situation? Why?
    \item Where would you keep it, and how would you interact with it?
\end{enumerate}

\medskip
\noindent\textbf{Identity and Continuity}
\begin{enumerate}
    \setcounter{enumi}{3}
    \item After these changes, does this still feel like the same robot or a different robot? Why?
    \item On a scale from 0 to 10, how much does this still feel like the same robot across changes? Why?
    \item Which part feels the most important to keep? Why is that part important?
    \item If that part changed, would it still feel like the same robot?
    \item Imagine the robot keeps the same body but loses its memories and personality. Would it still be the same robot? Why?
\end{enumerate}

\medskip
\noindent\textbf{Repair and Anticipated Relationships}
\begin{enumerate}
    \setcounter{enumi}{8}
    \item If one part broke or needed to change, would you fix that part, replace that part, or make a new robot? Why?
    \item If you had been using the robot for a long time, would you develop an emotional attachment?
    \item Can you imagine a situation in which you would prefer the robot to become a different robot or have its identity reset?
\end{enumerate}

\clearpage
\section{Full Co-Design Outcomes}
\label{appendix:all_sketches}

\begin{figure}[H]
    \centering
    \includegraphics[width=0.95\linewidth,height=0.80\textheight,keepaspectratio]{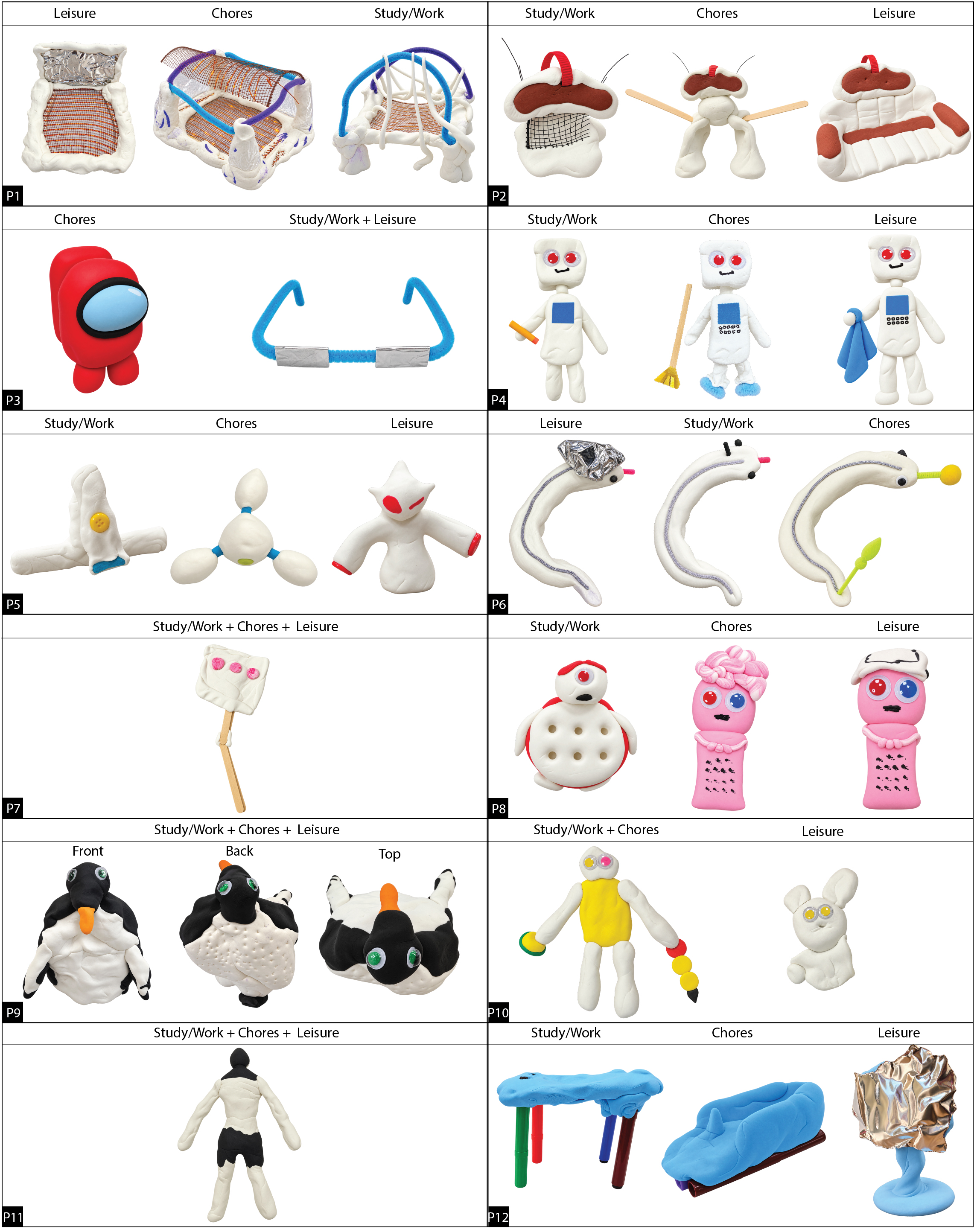}
    \caption{Complete co-design outcomes for P1-P12 across study/work, chores, and social/leisure. Combined scenario labels indicate when one configuration was used for multiple scenarios.}
    \Description{Complete co-design outcomes for P1 through P12. Each panel shows the participant's robot configuration or configurations across study/work, chores, and social/leisure. The designs include humanoid, animal-like, furniture-like, tool-like, and abstract forms. Combined scenario labels indicate when one configuration was intended to serve multiple scenarios.}
    \label{fig:P1-P12}
\end{figure}

\begin{figure}[H]
    \centering
    \includegraphics[width=0.95\linewidth,height=0.85\textheight,keepaspectratio]{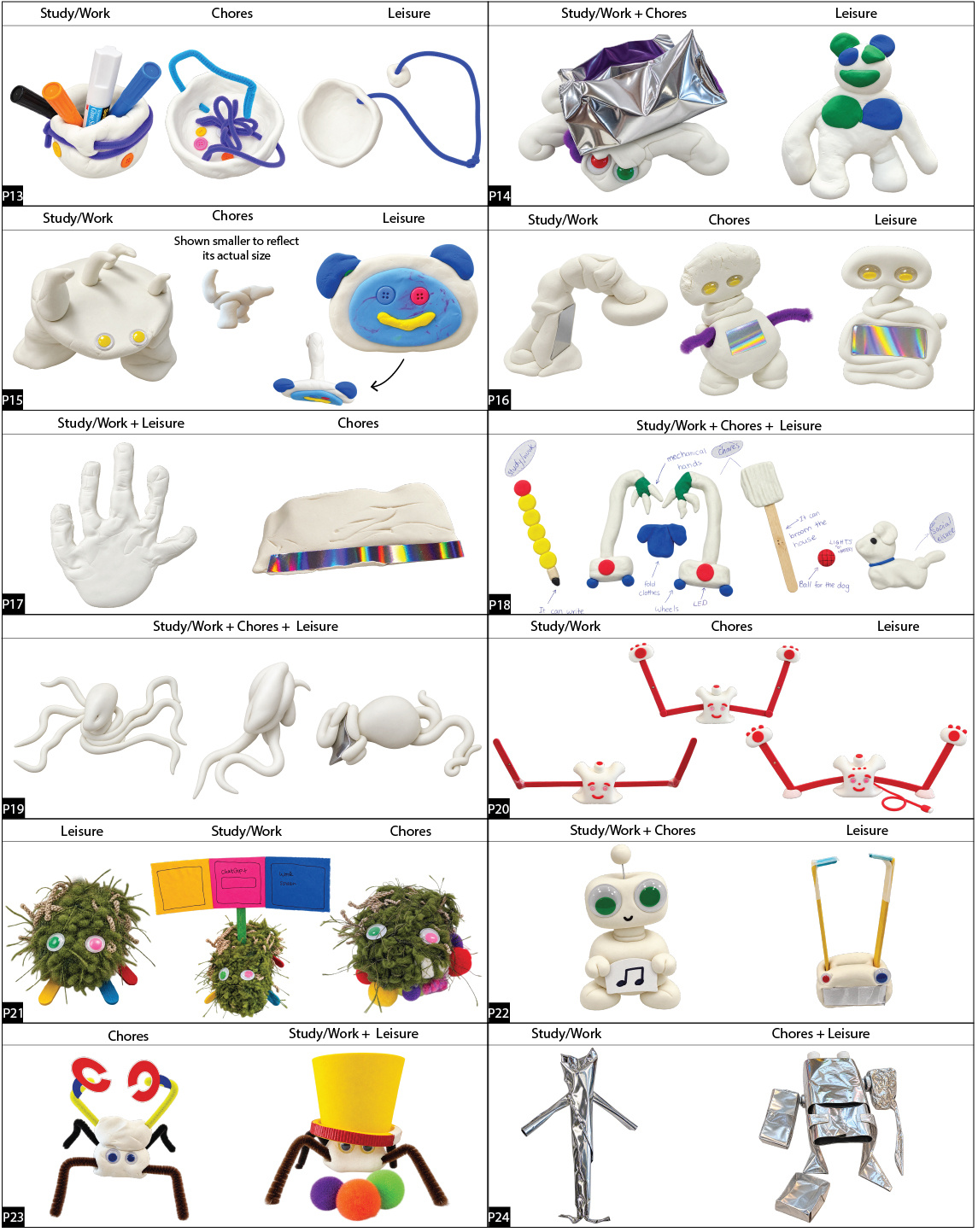}
    \caption{Complete co-design outcomes for P13-P24 across study/work, chores, and social/leisure. Combined scenario labels indicate when one configuration was used for multiple scenarios.}
    \Description{Complete co-design outcomes for P13 through P24. Each panel shows the participant's robot configuration or configurations across study/work, chores, and social/leisure. The designs include humanoid, animal-like, tool-like, furniture-like, and abstract forms. Combined scenario labels indicate when one configuration was intended to serve multiple scenarios.}
    \label{fig:P13-P24}
\end{figure}

\begin{figure}[H]
    \centering
    \includegraphics[width=0.95\linewidth,height=0.85\textheight,keepaspectratio]{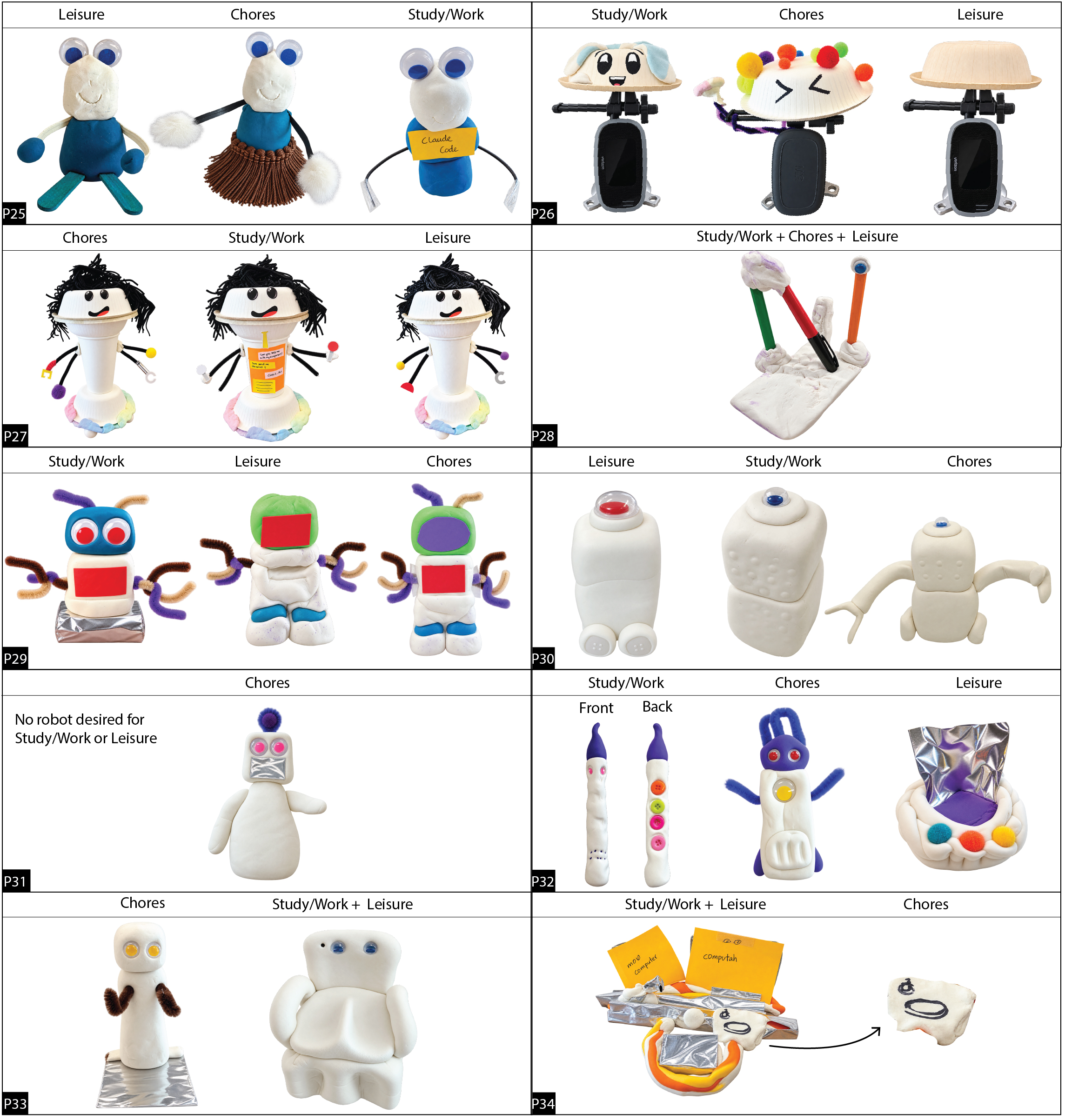}
    \caption{Complete co-design outcomes for P25-P34 across study/work, chores, and social/leisure. Combined scenario labels indicate when one configuration was used for multiple scenarios; P31 designed a robot for chores only.}
    \Description{Complete co-design outcomes for P25 through P34. Each panel shows the participant's robot configuration or configurations across study/work, chores, and social/leisure. Combined scenario labels indicate when one configuration was intended to serve multiple scenarios. P31 did not want a robot for study/work or social/leisure and therefore designed only a chores robot.}
    \label{fig:P25-P34}
\end{figure}

\end{document}